\documentclass[aps,pra,twocolumn,showpacs,superscriptaddress,preprintnumbers,amsmath,amssymb]{revtex4-2}
    
    \usepackage[utf8]{inputenc}
    \usepackage[english]{babel}
    \usepackage{float}
    \usepackage{setspace}
    \usepackage{booktabs}
    \usepackage{multirow}
    \usepackage{amsmath,amssymb}
    \usepackage{amsthm}
    \usepackage{mathtools}
    \usepackage{caption}
    \usepackage{lipsum}
    \usepackage{tabularx}
    \usepackage{natbib}
    \usepackage{graphicx}
    \usepackage{bbm}
    \usepackage{comment}
    \usepackage{array}
    \usepackage{rotating}
    \usepackage[ruled,vlined]{algorithm2e}
    \usepackage{hyperref}
    \hypersetup{breaklinks=true}
    \hypersetup{
    colorlinks=true,
    linkcolor=blue,
    citecolor=blue,
    urlcolor=magenta
    }
    \usepackage{makecell}
    \setcellgapes{2.3pt}
        
    \usepackage{subcaption} 
    \usepackage{physics}
    \usepackage{amsmath}
    \usepackage{xcolor}
    \DeclareMathSizes{10}{10}{7}{5}
    \usepackage{adjustbox,expl3,etoolbox}
    \usepackage{ragged2e}
    \letcs\replicate{prg_replicate:nn}

    \newtheorem{theorem}{Theorem}

    \newtheorem{lemma}{Lemma}[section]

    \newtheorem{proposition}{Proposition}
    \newtheorem{samplingalgorithm}{Algorithm}
     
    \newcolumntype{M}[1]{>{\centering\arraybackslash}m{#1}}

    \usepackage[normalem]{ulem}

\allowdisplaybreaks

    \newcommand{\TV}{\operatorname{TVD}}
    \newcommand{\KL}{\operatorname{KLD}}
    \newcommand{\trho}{\tilde{\rho}}
    \newcommand{\tp}{\tilde{p}}
    
    \newcommand{\pM}{p_{\mathrm{M}}}
    \newcommand{\given}{\,|\,}

\begin{document}
\title{Sampling from Pauli Representations of Quantum States}

\author{Michele Minervini}
\affiliation{Institute of Physics, {\'E}cole Polytechnique F\'ed\'erale de Lausanne (EPFL), Lausanne, Switzerland}
\affiliation{School of Electrical and Computer Engineering, Cornell University, Ithaca, New
York 14850, USA}

\author{Josh Goldman}
\affiliation{Institute of Physics, {\'E}cole Polytechnique F\'ed\'erale de Lausanne (EPFL), Lausanne, Switzerland}

\author{Mark M.~Wilde}
\affiliation{School of Electrical and Computer Engineering, Cornell University, Ithaca, New
York 14850, USA}

\author{Zoë Holmes}
\affiliation{Institute of Physics, {\'E}cole Polytechnique F\'ed\'erale de Lausanne (EPFL), Lausanne, Switzerland}
\affiliation{Centre for Quantum Science and Engineering, {\'E}cole Polytechnique F\'ed\'erale de Lausanne (EPFL), Lausanne, Switzerland}

\author{Manuel S.~Rudolph}
\affiliation{Institute of Physics, {\'E}cole Polytechnique F\'ed\'erale de Lausanne (EPFL), Lausanne, Switzerland}
\affiliation{Centre for Quantum Science and Engineering, {\'E}cole Polytechnique F\'ed\'erale de Lausanne (EPFL), Lausanne, Switzerland}

\date{\today}

\begin{abstract}
    Sampling the results of quantum-mechanical experiments comes naturally to quantum computers and is believed to be hard for classical computers, making it a popular route toward quantum advantage.
    This raises the question of when a simplified classical representation
    of the quantum state can still produce accurate samples.
    Here we present an autoregressive algorithm that samples from the Pauli expectation values of a quantum state, with locally normalized probabilities that remain valid for approximate states. In particular, we prove that accurate representations of reduced states yield globally accurate samples, without needing a globally accurate state, whenever the conditional mutual information (CMI) between measurement outcomes decays quickly. Using Patchwork Pauli Propagation to evolve such reduced states, we simulate and sample quantum states from three prominent works.  
    First, we sample from warm-started QAOA circuits of depth 6 on random 3-regular graphs with up to $100\,000$ qubits. 
    Second, on near-symmetric Max-SAT problems proposed for an exponential speedup with one-layer QAOA, we find the planted solution in a time linear in the number of gates and with asymptotically a constant factor more samples than the noiseless QAOA.  
    Finally, we simulate a recent sample-based Krylov quantum diagonalization experiment, generating millions of samples per second and reaching the exact ground-state energy with fewer samples than the quantum device.
\end{abstract}

\maketitle

\section{Introduction}\label{sec:intro}

Sampling from a quantum state is both a nuisance and a resource in quantum computing. On the one hand, it is the only way to extract information from a quantum device. It introduces statistical noise into quantum computations and often prevents small quantities from being estimated accurately.
On the other hand, sampling is strongly believed to be classically hard~\cite{bremner2011classical, bremner2016average, aaronson2011computational, aaronson2016complexity, harrow2017quantum, bouland2019complexity}, harder than estimating expectation values of local observables~\cite{bremner2011classical, bravyi2021classical,angrisani2024classically}. The natural ability of quantum computers to sample has thus motivated sampling-based demonstrations of quantum advantage in synthetic benchmarks~\cite{google2019supremacy, zhong2020quantum, wu2021strong, madsen2022quantum, moses2023race, morvan2023phase}. Algorithms that use the measured bitstrings directly, such as quantum optimization~\cite{farhi2014quantum, zhou2020quantum, harrigan2021quantum, shaydulin2023evidence, abbas2024challenges}, generative modeling~\cite{perdomo2018opportunities, benedetti2019generative, liu2018differentiable, coyle2020born, sweke2021quantum, gao2022enhancing, zhu2019training, rudolph2022generation, rudolph2023trainability}, and sample-based quantum diagonalization~\cite{kanno2023quantum, robledo2025chemistry, yu2025skqd, kirby2026skqd}, also offer hope for an economic advantage in real-world applications.

Claims of quantum advantage are tested against classical simulation, with classical methods keeping pace with many quantum experiments~\cite{liu2021closing, pan2022solving, tindall2023efficient, kechedzhi2023effective, anand2023classical, liao2023simulation, rudolph2023classical, oh2023spoofing, beguvsic2024fast, tindall2025dynamics, mauron2025challenging}. Tensor networks, in particular those based on belief propagation~\cite{tindall2023efficient, tindall2025dynamics}, can also sample from evolving two-dimensional states, with the quality of sampling improving with increasing computational resources spent on contracting them~\cite{rudolph2025simulating}. Pauli propagation~\cite{rall2019simulation, rudolph2025pauli, beguvsic2024fast} is another emerging classical method, conventionally associated with backpropagating observables in the Heisenberg picture~\cite{beguvsic2023simulating, fontana2023classical, shao2023simulating, rudolph2023classical, schuster2024polynomial, angrisani2024classically, beguvsic2024real, gonzalez2024pauli, lerch2024efficient, cirstoiu2024fourier, angrisani2025simulating, fuller2025improved, teng2025leveraging}. Early foundational work~\cite{aharonov2022polynomial} has proved the existence of efficient Pauli propagation algorithms for sampling from noisy random circuits, but practical, general-purpose algorithms have remained elusive due to states often being exponentially dense in the Pauli basis. 

In this work, we present an algorithm that samples from the Pauli representation of a quantum state. The algorithm is autoregressive, efficient in the number of qubits and nonzero Pauli coefficients, and normalizes probabilities locally so that they remain valid for approximate representations. Importantly, we show that its sampling error splits exactly into the \textit{conditional mutual information} (CMI) that distant measurement outcomes share and the errors of reduced density matrices on small subsystems. Sampling is thus accurate whenever the reduced states are accurate and the CMI is low, even if no accurate description of the global state is available. This extends CMI-based guarantees for sampling from exact reduced states of shallow and noisy circuits~\cite{napp2022efficient, zhang2025classically} to more practical circuit regimes and approximate states.

To supply such reduced states at scale, we use \textit{Patchwork Pauli Propagation}, a simulation algorithm introduced in our companion work Ref.~\cite{rudolph2026support}. It is a variant of Pauli propagation that represents and evolves general quantum states through their reduced density matrices on small, overlapping patches of qubits. It thereby avoids the dense Pauli expansion of the global state. Patchwork Propagation is accurate for states that are \textit{spatially Markov}, that is, whose long-range or higher-order correlations can be predicted from shorter-range ones, a property closely related to low CMI.  
The sampler itself, however, only requires Pauli expectation values, and thus also applies when these come from other classical methods, a quantum computer, classical or quantum data.

We demonstrate our algorithm on three sampling-based applications for which quantum computers have been argued to plausibly attain a quantum advantage. First, we study the warm-start heuristic proposed in Ref.~\cite{he2026rwsqaoa} for the quantum approximate optimization algorithm (QAOA)~\cite{farhi2014quantum} applied to Max-Cut problems. While the authors stated that existing classical techniques cannot sample from their depth-6 circuits beyond a few hundred qubits, we accurately sample these circuits for up to $100\,000$ qubits and closely reproduce the expected cut fractions. Second, we simulate one-layer QAOA on the near-symmetric Max-SAT problems of Ref.~\cite{montanaro2024quantum}. Classical solvers tested there appear to require exponential time, yet we find the planted solution in time linear in the number of gates, with asymptotically a constant factor more samples than the noiseless QAOA. Finally, we simulate the circuits of the 49-qubit sample-based Krylov quantum diagonalization (SKQD) experiment in Ref.~\cite{kirby2026skqd}, and reach the ground-state energy with fewer samples than the device while sampling at faster rates.

\begin{figure}
    \centering
    \includegraphics[width=1.0\linewidth]{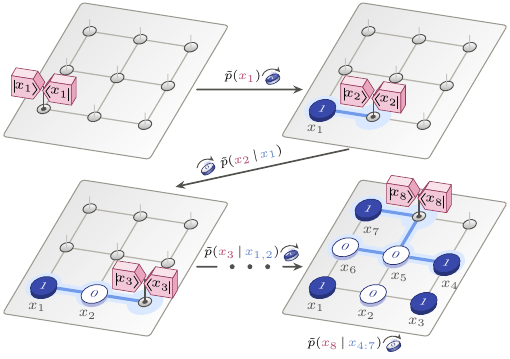}
    \caption{\textbf{Sampling one qubit at a time from an approximate state.}
The arrows follow sampling steps $1$, $2$, $3$, and $8$ on a $3\times 3$ lattice (the dots skip steps $4$ to $7$). At each step, the sampler evaluates the two possible outcomes of a local measurement (pink projector) using the Pauli coefficients on the current qubit and its context. The blue bonds mark the previously drawn bits used for conditioning. The sampler takes the absolute values of the two outcome weights and normalizes them to obtain the probabilities $\tilde p$ for the coin flip shown on each arrow. This gives valid probabilities even for approximate patch data. In the final panel, $x_8$ is drawn using only $x_4,\ldots,x_7$ (the nearest drawn qubits). Accurate reduced states on small patches of qubits then suffice for sampling whenever distant qubits share little conditional mutual information.}
    \label{fig:sampling_schematic}
\end{figure}

\section{Sampling from states in the Pauli basis}\label{sec:method}

\subsection{Preparing Pauli representations of states}\label{subsec:states}

Pauli propagation is a relatively recent method for simulating quantum circuits popularized largely by its success in simulating certain quantum computing demonstrations~\cite{beguvsic2024fast, rudolph2023classical, shao2023simulating}. So far, its primary mode of operation has been to evolve observables in the Heisenberg picture under the action of quantum circuits. This is because, in its standard formulation, Pauli propagation is fundamentally limited to evolving objects that are at least initially sparse in the Pauli basis and that do not evolve into objects with coefficients spread over exponential support in the Pauli basis, with no controlled way to approximate them. This might appear to disqualify pure states altogether, which always have a Pauli expansion 
\begin{equation}\label{eq:rho_pauli_expansion}
    \rho=2^{-n}\sum_{P}c_P\,P,\qquad c_P\coloneqq\Tr[P\rho]
\end{equation}
requiring storage of at least $2^n$ Pauli strings with nonzero coefficients $c_P$.

Recently, Ref.~\cite{rudolph2026thermal} showed that we can estimate explicit Pauli basis expansions of states for high-temperature Gibbs states. Starting from the maximally mixed state, which is proportional to the all-identity Pauli string, one can evolve under the action of Trotterized imaginary time operations. When truncating small Pauli coefficients during that evolution, Ref.~\cite{rudolph2026thermal} shows that states of sufficiently high temperature can be represented via an approximate state 
\begin{equation}\label{eq:trho}
    \trho\coloneqq2^{-n}\sum_{P}\tilde c_P\,P,\qquad \tilde c_I=1,
\end{equation}
with approximate coefficients $\tilde c_P \coloneqq\Tr[P\trho]$. An extension of Pauli propagation to pure states has remained elusive because their coefficients are always spread over an exponential number of Pauli strings, leaving little hope of obtaining a high-quality approximate state.

This outstanding challenge is resolved by our companion work~\cite{rudolph2026support}. It introduces \textit{patchwork Pauli propagation} (PwPP), a framework which can be understood as Pauli propagation capable of evolving pure or mixed states as long as they exhibit low spatial non-Markovianity~\cite{hayden2004structure, fawzi2015quantum, poulin2011markov} or little long-range \textit{conditional mutual information} (CMI). In effect, patchwork Pauli propagation partitions a quantum state into overlapping reduced density matrices written in the Pauli basis and evolves them under the action of quantum circuits. Concretely, it stores the coefficients of all Pauli strings that act non-trivially only inside sets of \textit{patches} $A\subset\{1,\dots,n\}$ covering the qubit sites. We write the (potentially approximate) reduced density matrices on patch $A$ as
\begin{equation}\label{eq:patch_state}
    \trho_A=2^{-|A|}\sum_{P\in A}\tilde c_P\,P,
\end{equation}
where the sum runs over the $4^{|A|}$ Pauli strings on $A$. Only Pauli basis coefficients that are fully supported by at least one patch are stored.
Such a representation is lossy for general states but can remain accurate and informative, as Ref.~\cite{rudolph2026support} shows. The simplest example is any product state, which is exactly but implicitly represented as the tensor product of single-site density matrices with $|A|=1$. This example, of course, can quickly break down during evolution under the action of a quantum circuit.

When applying a quantum circuit, the stored coefficients are evolved gate by gate in the Schr\"odinger picture. For a Pauli rotation $U=e^{-i\theta G/2}$ generated by a Pauli string $G$, the coefficient of a stored string $P$ that anticommutes with $G$ is updated as
\begin{equation}\label{eq:pwpp_update}
    \tilde c_P\leftarrow\cos\theta\,\tilde c_P+\sin\theta\,\tilde c_Q,\qquad Q\coloneqq iGP,
\end{equation}
while the coefficients of strings that commute with $G$ stay unchanged~\cite{rudolph2025pauli}. When the Pauli string $Q$ lies inside a patch, its coefficient $\tilde c_Q$ is known and the update is exact. When $Q$ is not stored in any patch, Ref.~\cite{rudolph2026support} proposes a way of estimating the missing coefficient via a \textit{conditional closure} that estimates the coefficient from the stored ones. In effect, the closure acts as an effective model for how the stored density matrices and their ``environment'' interact, and that model is often accurate when CMI between far sites is low.

\subsection{Sampling from Pauli representations}\label{subsec:representation}

Our goal is to sample bitstrings $x=x_1\cdots x_n$, with $x_j\in\{0,1\}$, from an $n$-qubit state $\rho$ represented in the Pauli basis, according to the Born probabilities
\begin{equation}
    p(x)=\operatorname{Tr}\!\left[|x\rangle\langle x|\rho\right].
    \label{eq:sampling-born}
\end{equation}
One way to do this is to sample autoregressively~\cite{larochelle2011nade,vandenoord2016pixel}, drawing one bit at a time using the chain rule
\begin{equation}
    p(x)=\prod_{j=1}^n p(x_j\mid x_{<j}),
    \label{eq:sampling-chain}
\end{equation}
where $x_{<j}=x_1\cdots x_{j-1}$ denotes the bits drawn before site $j$. Sampling thus reduces to computing a conditional probability and flipping a classical coin at each step~\cite{pashayan2020estimation,vandennest2010classical,jozsa2008foundations,bravyi2022simulate}. With the exact conditional probabilities, this procedure draws bitstrings exactly according to $p$, as in autoregressive sampling from matrix product states~\cite{ferris2012perfect} and neural quantum states~\cite{sharir2020deep,Hibat_Allah2020RNNs}.

The question now shifts to how we compute the conditional probabilities from the Pauli coefficients available to us. Each conditional probability is a ratio of two marginals, $p(x_j\mid x_{<j})=p(x_{<j},x_j)/p(x_{<j})$, and each marginal is a signed sum of Pauli coefficients. On the first two sites, for example,
\begin{align}
    p(x_1)&=\tfrac12\big[1+(-1)^{x_1}c_{Z_1}\big],\\
    p(x_1,x_2)&=\tfrac14\big[1+(-1)^{x_1}c_{Z_1}+(-1)^{x_2}c_{Z_2}\nonumber\\
    &\qquad\;+(-1)^{x_1+x_2}c_{Z_1Z_2}\big].
\end{align}
In general, the marginal on $k$ sites is such a sum over the $2^k$ diagonal Pauli strings on these sites, that is, those containing only $I$ and $Z$ [Eq.~\eqref{eq:marginal} in Appendix~\ref{app:prelim}].

Conditioning on all earlier bits, however, requires the coefficients of strings on up to $n$ sites, which the Pauli representation may not contain. As a simple example, consider three sites. The last factor of the chain rule, $p(x_3\mid x_1,x_2)=p(x_1,x_2,x_3)/p(x_1,x_2)$, requires all eight diagonal coefficients on the three sites.
Now suppose that we only know the Pauli coefficients on the pairs $(1,2)$ and $(2,3)$, so that neither $c_{Z_1Z_3}$ nor $c_{Z_1Z_2Z_3}$ is available. We can then still attempt to predict $x_3$ from $x_2$ alone, by approximating
\begin{equation}
    p(x_3\mid x_1,x_2) \approx p(x_3\mid x_2)=\frac{p(x_2,x_3)}{p(x_2)},
    \label{eq:approx_conditional}
\end{equation}
which only requires the coefficients on the pair $(2,3)$. This approximation is exact if $x_1$ and $x_3$ are conditionally independent given $x_2$. More generally, as we discuss in the next subsection, the conditional mutual information $I(x_3;x_1\mid x_2)$ quantifies the information lost by dropping the dependence on $x_1$.

Our sampler conditions the bit of site $j$ only on the bits $x_{C_j}$ of a subset $C_j\subseteq\{1,\ldots,j-1\}$ of the earlier sites, which we call its \textit{context}, so that
\begin{equation}
    p(x_j\mid x_{<j})\approx p(x_j\mid x_{C_j})=\frac{p(x_{C_j},x_j)}{p(x_{C_j})}.
    \label{eq:sampling-context}
\end{equation}
The right-hand side depends only on the reduced state on $C_j\cup\{j\}$. A short context is thus useful when we can represent this reduced state accurately and the omitted bits carry little additional information about $x_j$. It can even be more accurate than conditioning on all earlier bits when the coefficients of higher-weight Pauli strings are less accurate (or non-existent).

Additionally, the coefficients available to us are, in all likelihood, only approximate. With estimates $\tilde c_P$ in place of the exact $c_P$, the same signed sums give estimates $q(x_A)$ of the marginals $p(x_A)$ on any set of sites $A$, which we call \textit{quasi-marginals}. Quasi-marginals can be negative, even when every coefficient lies in $[-1,1]$, because the stored coefficients need not be those of a valid state. To obtain valid probabilities regardless, we take the absolute values of the two quasi-marginals that extend the drawn bits $x_{C_j}$ by $x_j=0$ and by $x_j=1$, and normalize them by their sum. That is, we draw $x_j$ with probability
\begin{equation}
    \tilde p(x_j\mid x_{C_j})=\frac{|q(x_{C_j},x_j)|}{|q(x_{C_j},0)|+|q(x_{C_j},1)|}.
    \label{eq:sampling-normalized}
\end{equation}
This is a valid probability for any values of the coefficients, and it reduces to $p(x_j\mid x_{C_j})$ when they are exact. If both quasi-marginals are zero, we draw the two outcomes with equal probability. Figure~\ref{fig:sampling_schematic} illustrates these steps on a $3\times3$ lattice.

Repeating this draw for every site, in a chosen sampling order and with chosen contexts, generates a string $x$ with probability
\begin{equation}
    \tilde p(x)=\prod_{j=1}^n \tilde p(x_j\mid x_{C_j}).
    \label{eq:sampling-output}
\end{equation}
Crucially, this probability is computed on the fly as we sample. It can also be evaluated for any given bitstring $x$ with the same computational resources.

The same procedure applies whether the coefficients come from a
truncated Pauli expansion, as in imaginary-time Pauli
propagation~\cite{rudolph2025pauli,rudolph2026thermal}, or from
overlapping patches as in patchwork Pauli propagation~\cite{rudolph2026support}. For patchwork propagation, a natural choice is
to keep the new site and its context within a single stored patch.
A patch of $\ell$ sites then allows us to condition on at most
$\ell-1$ earlier outcomes. We denote the maximum context size by
$D=\max_j |C_j|$ and give the full sampling algorithm in Appendix~\ref{app:algorithm}. When $C_j=\{1,\ldots,j-1\}$ for every $j$, each bit is conditioned
on all previously drawn bits, as in the chain rule of
Eq.~\eqref{eq:sampling-chain}. We call this choice \emph{full context}.

It is worth noting that an explicit classical simulation of the reduced states can also be skipped if one is given (possibly approximate) Pauli expectation values of the evolved states. This includes expectation values estimated via a quantum device, ones estimated by other classical simulation tools such as tensor networks or Pauli propagation, or expectations from classical or quantum data (see Appendix~\ref{app:mnist} for sampling the MNIST dataset via its moments). 

Furthermore, the sampling order can be chosen freely, but with short contexts it can strongly affect the accuracy of the samples. Bits that carry a lot of information about each other should be ordered such that the earlier ones can enter the context of the others. A simple choice that requires no knowledge of the final state is to follow the connectivity graph of the circuit, for example, by snaking through the rows of a lattice or by a breadth-first search through arbitrary connectivity graphs. This choice works well when the interactions are of similar strength. More robust orders can be built from the mutual information between pairs of bits, estimated from the approximate state itself. Note that the context need not contain the $D$ last drawn bits, and could instead be the $D$ closest sites that have already been drawn. We compare some choices in Appendix~\ref{subsec:order}.

\subsection{Theoretical guarantees}\label{subsec:bound}

In the following, we show that our algorithm is efficient for any efficiently representable state and identify the conditions under which it remains accurate relative to the target quantum state despite approximations in the representations. 

We start with the cost of drawing a sample. Notably, the number of stored Pauli coefficients does not enter it---only the number $M_Z$ of \textit{diagonal} Pauli strings, which are strings only carrying $I$ or $Z$ Paulis on every site. Any strings containing $X$ or $Y$ may be relevant for evolving the state, but at the time of sampling no longer contribute in any form. We thus find the following sampling complexity.
\begin{theorem}[Time complexity]\label{thm:cost}
Let $\trho$ be a potentially approximate state that stores $M_Z$ diagonal strings. Our sampling algorithm draws a sample using the following number of operations on Pauli strings:
\begin{enumerate}
    \renewcommand{\labelenumi}{(\roman{enumi})}
    \item $O(n+M_Z)$ for full context,
    \item $O(n\min\{M_Z,2^{D}\})$ with context $D$.
\end{enumerate}
\end{theorem}
We refer to Appendix~\ref{app:cost} for the proof of Theorem~\ref{thm:cost}. The complexity with full context is, perhaps surprisingly, potentially lower than that with a smaller one. This is because each step $j$ can reuse the joint probability computed at step $j-1$, so that every stored diagonal string is read only once per sample. Both approaches benefit from pre-computing relevant quantities or bringing the stored coefficients into a format that accelerates repeated sampling. Particularly with short contexts, we can compute the conditional probabilities once in $O(nD\,2^D)$ operations and reuse them for all samples, each of which then costs only $O(nD)$ operations (Appendix~\ref{app:cost}).
This makes sampling \textit{very} fast in practice, quite routinely achieving sampling rates of over one million per second for our large-scale numerical simulations in Section~\ref{sec:numerics}. Each sample further comes with its probability $\tp(x)$ for free, which is especially useful for computing distances between distributions.

\medskip

We now turn to the error incurred by our sampling algorithm when either the representation is approximate or we operate with incomplete context. We quantify the error by the total variation distance (TVD)
\begin{equation}\label{eq:tvd}
    \TV(p,\tp)\coloneqq\frac12\sum_x|p(x)-\tp(x)|,
\end{equation}
and present the following error bound based on the approximation error of our state representation.
\begin{theorem}[Trace-norm bound]\label{thm:global}
Let $p$ be the Born distribution of a state $\rho$, and let $\tp$ be the distribution~\eqref{eq:sampling-output} sampled from an approximate state $\trho$ with full context. Then
\begin{equation}\label{eq:tv_global}
    \TV(p,\tp)\le\|\rho-\trho\|_1,
\end{equation}
where $\|\cdot\|_1$ is the trace norm, i.e., the sum of the singular values.
\end{theorem}
This theorem underscores the observation that sampling is exact when our representation of the state is exact, and that sufficiently small errors in the state result in samples that are drawn from a distribution that is close to the ideal Born distribution. We refer to Appendix~\ref{app:global} for the proof of this statement as well as a stronger version that includes a dependence on the size of negative eigenvalues in $\trho$.

While simple, the above guarantee can quickly become loose for realistic state approximations, in particular for pure states. A pure state has nonzero coefficients on exponentially many Pauli strings. A compressed representation that does not store all of them, such as the patchwork representation, is thus far from the state in trace norm, and the bound of Theorem~\ref{thm:global} becomes vacuous.
As an example, consider the product state $|0\rangle^{\otimes n}$, which clearly can be sampled site-by-site independently using only single-qubit strings $Z_j$, yet the bound of Theorem~\ref{thm:global} exceeds 1 for $n\ge3$ because none of their products is stored (see the end of Appendix~\ref{app:global}).

In the product-state example, knowing the earlier outcomes gives us
no additional information about the next bit. To see what is lost
more generally, return to the three-qubit example and suppose the
pair marginals are exact. When we predict $x_3$ from $x_2$ alone,
our uncertainty about its outcome is $H(x_3\mid x_2)$, where $H$
denotes the conditional Shannon entropy~\cite{cover1999elements}. If we also know $x_1$, this uncertainty
falls to $H(x_3\mid x_1,x_2)$. The increase in uncertainty from
shortening the context is therefore
\[
    H(x_3\mid x_2)-H(x_3\mid x_1,x_2)
    = I(x_3;x_1\mid x_2).
\]
That is, the conditional mutual information (CMI) measures exactly how much
the omitted bit would have helped us predict the next outcome, on
average over the measurement results.
For a general sampling step $j$, the corresponding quantity is
\begin{equation}
    I_j \coloneqq I(x_j;x_{<j}\mid x_{C_j}).
    \label{eq:sampling-cmi}
\end{equation}
It is the additional information that the full history carries about
$x_j$ once the outcomes on its context $C_j$ are known.

When working with CMI, it often becomes natural to work with the Kullback--Leibler divergence (KLD) as a distance measure between distributions. It is defined as
\begin{equation}\label{eq:kl}
    \KL(p\|\tp)\coloneqq\sum_xp(x)\log\frac{p(x)}{\tp(x)},
\end{equation}
where $\log$ is the natural logarithm. We note that the KLD bounds the TVD via Pinsker's inequality, $\TV(p,\tp)\le\sqrt{\KL(p\|\tp)/2}$. 
Interestingly, we find that the KLD splits exactly into two sources of error, which we call the \textit{CMI error} and the \textit{state error}. Using the chain rule for relative entropy~\cite{cover1999elements} and CMI-based error bounds for sampling from shallow and noisy circuits~\cite{napp2022efficient, zhang2025classically}, we obtain the following identity and bound, which we prove in Appendix~\ref{app:proof}.

\begin{theorem}[Sampling from approximate reduced states]
\label{thm:sampling-reduced-states}
Let $p$ be the Born distribution of $\rho$, and let $\tilde p$ be
the distribution sampled from $\tilde\rho$ using contexts $C_j$.
Write $A_j=C_j\cup\{j\}$ and let $I_j$ denote the conditional
mutual information in Eq.~\eqref{eq:sampling-cmi}.

\emph{(i) KLD decomposition equality.}
The relative entropy splits exactly into a CMI error and a state
error,
\begin{equation}
    \operatorname{KLD}(p\|\tilde p)
    = \underbrace{\sum_{j=1}^n I_j}_{\text{CMI error}}
    + \underbrace{\sum_{j=1}^n L_j}_{\text{state error}},
    \label{eq:sampling-relative-entropy}
\end{equation}
where $L_j$ is the error in the conditional distribution of bit $j$,
averaged over the true outcomes of its context,
\begin{equation}
    L_j =
    \mathbb{E}_{x_{C_j}\sim p_{C_j}}\!\left[
    \operatorname{KLD}\!\left(
        p(\cdot\mid x_{C_j})\,\|\,\tilde p(\cdot\mid x_{C_j})
    \right)\right].
    \label{eq:sampling-conditional-error}
\end{equation}

\emph{(ii) TVD bound.}
The total variation distance is bounded by
\begin{equation}
    \operatorname{TVD}(p,\tilde p)
    \leq \sqrt{\frac12\sum_{j=1}^n I_j}
    + \sum_{j=1}^n
      \bigl\|\rho_{A_j}-\tilde\rho_{A_j}\bigr\|_1 .
    \label{eq:sampling-local-state-bound}
\end{equation}
\end{theorem}

The two parts of the theorem explain when a shorter context can give
more accurate samples. A larger context retains more information about the next bit, but
also requires Pauli coefficients on a larger set of qubits to be present and accurate.
This trade-off appears as an exact decomposition of the relative
entropy into the information lost by shortening the context and the
error in the conditional probabilities computed on that context.
In total variation distance, the same two sources of error give a
bound in terms of the conditional mutual information and the
trace-norm errors of the reduced states.
In both cases, if the CMI decays exponentially with the distance covered by the conditioning region, the first term stays small on any number of qubits $n$ as long as this distance grows as $\log n$ times the decay length, which is known as the \textit{Markov length}~\cite{sang2025stability, zhang2025classically}.

In Appendix~\ref{subsec:exact}, we compute the quantities in Theorem~\ref{thm:sampling-reduced-states} exactly on square lattices of up to $25$ qubits, where the CMI error and the state error cross over as expected [Fig.~\ref{fig:tradeoff}]. As a rule of thumb, when using patchwork propagation with patches of size $\ell$, we can recommend $D \approx \ell/2$, or larger (up to the maximum $D=\ell-1$) if the state is believed to be very accurately represented, and smaller if the state is believed to be very approximate.

\section{Large-scale numerical demonstrations}\label{sec:numerics}

In this section, we validate our sampling algorithm on examples from three recent studies of sample-based quantum algorithms: a warm-started QAOA for Max-Cut from Ref.~\cite{he2026rwsqaoa}, a one-layer QAOA for near-symmetric Max-SAT problems from Ref.~\cite{montanaro2024quantum}, and the $49$-qubit sample-based Krylov quantum diagonalization from Ref.~\cite{kirby2026skqd}. We represent and evolve quantum states using the patchwork Pauli Propagation approach presented in our companion paper~\cite{rudolph2026support}, and sample the resulting states using the algorithm of Section~\ref{subsec:representation}. 

\subsection{Warm-started QAOA for Max-Cut}\label{subsec:qaoa}

\begin{figure*}[t]
    \centering
    \includegraphics{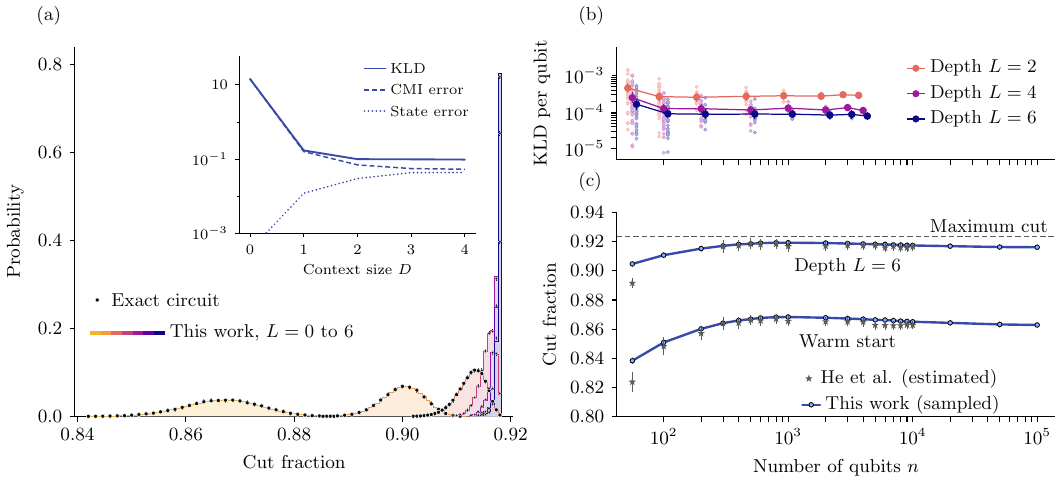}
    \caption{\textbf{Sampling warm-started QAOA on up to $10^5$ qubits.} (a) Distribution of the cut fraction on a graph of $1000$ qubits for samples of the exact circuit (dots) and for our samples (histograms), from the warm start ($L=0$) to depth $L=6$. Inset: KLD between the Born distribution and our sampled distribution of the depth-6 state against the context size $D$, split into CMI error and state error [Eq.~\eqref{eq:sampling-relative-entropy}], averaged over two graphs of $1000$ qubits. (b) KLD per qubit against the number of qubits at depths 2, 4 and 6, for single graphs (light dots) and averaged over graphs (dark dots). (c) Average cut fraction of our samples (blue) and the estimates of Ref.~\cite{he2026rwsqaoa} (grey) against the number of qubits, at depth 6 (upper curves) and for the warm start (lower curves). Dashed line: upper bound on the maximum cut fraction of large random 3-regular graphs~\cite{harangi2025rsb}.}
    \label{fig:qaoa}
\end{figure*}

The quantum approximate optimization algorithm (QAOA)~\cite{farhi2014quantum} is one of the algorithms that motivated hope for quantum advantages in real-world tasks using noisy quantum devices. QAOA can be understood as a digitized version of the adiabatic algorithm aiming to find low-energy solutions to diagonal, $Z$-type Hamiltonians that represent a binary optimization problem. A common example is Max-Cut, in which the vertices of a graph with edges $E$ are to be divided into two sets such that as many edges as possible connect one set to the other. With one qubit per vertex, the best cuts are the lowest-energy bitstrings of the Hamiltonian
\begin{equation}\label{eq:maxcut}
    H=\sum_{(i,j)\in E}Z_iZ_j,
\end{equation}
since an edge contributes $-1$ if it is cut and $+1$ otherwise. The QAOA circuit alternates evolutions under the Hamiltonian and a mixing operator $H_M$, and prepares the state
\begin{equation}\label{eq:qaoa}
    |\psi_L\rangle=\prod_{t=1}^{L}e^{-i\beta_tH_M}\,e^{-i\gamma_tH}\,|\psi_0\rangle,
\end{equation}
with angles $\gamma_t$ and $\beta_t$. The number $L$ of these alternations is called the depth of the circuit. Often, the mixing operator is $H_M=\sum_iX_i$ and the initial state is its eigenstate $|\psi_0\rangle=|+\rangle^{\otimes n}$.

He \emph{et al.}~\cite{he2026rwsqaoa} study, in the context of a Max-Cut problem, a heuristic for \textit{warm-starting} QAOA (i.e., for finding initial states or parametrizations that already favor good, low-energy solutions~\cite{egger2021warm, tate2023warm}).
The authors propose an algorithm that they call regularized warm-started QAOA (RWS-QAOA), which starts from a classically optimized product state $|\psi_0\rangle=\bigotimes_iR_y(\theta_i)|0\rangle$. The angles $\theta_i$ are chosen to lower the energy of this state, with a regularization term that discourages qubits from polarizing and forming a single bitstring. Also, the mixer terms of the QAOA circuit are tilted toward the locally optimized initial state. That is, the mixing operator becomes $H_M(\theta)=\sum_i(\sin\theta_i\,X_i+\cos\theta_i\,Z_i)$, of which the warm start is again an eigenstate (see Appendix~\ref{app:qaoa_details} for details).

The authors tested their warm start by estimating the energy, or \textit{cut fraction}, of RWS-QAOA on large 3-regular graphs up to $10\,000$ qubits, which is efficient for shallow enough circuits (here up to depth 6) due to the limited operator light cone of the individual Pauli strings in the Max-Cut Hamiltonian. However, they argue that sampling from the evolved state is not feasible as the number of qubits grows, and that quantum devices might be required to produce samples from the shallow QAOA circuits that enjoy their warm start.

Our analysis in Section~\ref{subsec:bound} suggests that the number of qubits is not a fundamental obstacle to sampling. A faithful representation of the global state is not required for accurate sampling as long as the CMI drops off quickly enough with the context size, in which case accurate reduced states on small subsystems suffice. Here, we show that the RWS-QAOA states are of this kind. We replicate the warm-start strategy of Ref.~\cite{he2026rwsqaoa}, simulate the depth-6 QAOA circuit, and generate samples from the state. 
We employ Patchwork Pauli propagation with patch sizes up to $\ell=5$ and context $D=\ell-1$, so that every bit is drawn from a reduced state on at most five qubits.

To test how well such local samples represent the state globally, we compare our sampled distribution with the exact Born distribution on two graphs of $1000$ qubits. Exact values at this size are not generally possible, but here rest on the warm start, which places about two thirds of the qubits in $|0\rangle$ or $|1\rangle$ up to a probability below $10^{-3}$ of measuring the other outcome. We set these qubits exactly to the nearest basis states with negligible effect on the cut fraction, and they remain fixed throughout the circuit. Hence, the states factorize into independent clusters of the remaining qubits that share no CMI with each other. We choose two graphs on which every cluster too large for a state vector is a tree, so that it can be contracted exactly. Exact samples then follow from our sampling algorithm with full contexts and exact reduced states, for which both errors of Theorem~\ref{thm:sampling-reduced-states} vanish. For more details we refer to Appendix~\ref{app:qaoa_details}.

Fig.~\ref{fig:qaoa}(a) shows the distribution of the cut fraction on one of these graphs, from the warm start to depth 6. At every depth, the distribution for our samples closely follows that of the exact circuit, and deeper circuits shift this distribution toward larger cuts. The inset of Fig.~\ref{fig:qaoa}(a) shows the KLD between the Born distribution and our sampled distribution of the depth-6 state, and its split into the CMI error and the state error of Theorem~\ref{thm:sampling-reduced-states} as a function of the context $D$. When every bit is drawn independently ($D=0$), the CMI error is large. However, the overall error, and particularly the CMI error, decays quickly with more context. On the other hand, the state error grows with $D$ and becomes comparable to the remaining CMI error at the largest contexts. Because the CMI drops off this quickly, samples drawn from reduced states on at most five qubits are also accurate samples of the whole $1000$-qubit state, with KLD values near $0.1$. For details on our exact verification, we refer to Appendix~\ref{app:qaoa_details}.

Fig.~\ref{fig:qaoa}(b) shows how this error depends on the number of qubits. On graphs of $56$ to $4000$ qubits where large clusters are exclusively trees, we estimate the KLD with our state representation against exact samples at depths 2, 4 and 6. At each depth, the KLD per qubit remains approximately constant from $100$ qubits on, at about $10^{-4}$ for depth 6. That is, each bit is drawn as accurately on large graphs as on small ones. Since the KLD is a sum of one term per qubit [Eq.~\eqref{eq:sampling-relative-entropy}], its total then grows linearly with the number of qubits, as it does for any sampler with a fixed error per qubit. Local quantities such as the energy/cut-fraction remain faithful at every size.

The cut fractions computed by averaging the samples drawn from the $L=6$ warm-started QAOA circuit are shown in Fig.~\ref{fig:qaoa}(c). They closely match the estimates computed via light cone expectation values, as was originally done in Ref.~\cite{he2026rwsqaoa} up to $10^4$ qubits. The largest of our quantum circuit simulations on up to $10^5$ qubits, together with sampling $20\,000$ bitstrings, took approximately 16 minutes with 16 threads and $20$GB peak RAM usage on a cluster CPU node.

\subsection{One-layer QAOA for near-symmetric Max-SAT}\label{subsec:maxsat}

\begin{figure}[t]
    \centering
    \includegraphics{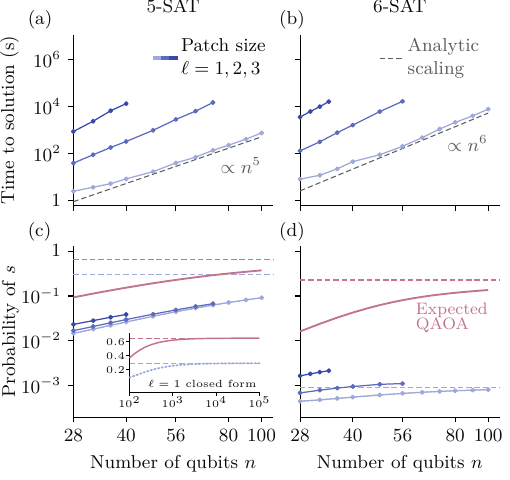}
    \caption{\textbf{Simulating and sampling one-layer QAOA on near-symmetric Max-SAT problems.} (a, b) Time on one CPU core until the planted bitstring $s$ is sampled, for patch sizes $\ell=1$ to $3$ (light to dark), on the 5-SAT and 6-SAT families of Ref.~\cite{montanaro2024quantum}. Dashed: the asymptotic analytic time scaling of our algorithm for $\ell=1$ (i.e., the growth $\propto n^k$ of the number of gates in the circuit). (c, d) Probability $\tilde p(s)$ in the evolved approximate state. Pink: a shot of the exact QAOA on the symmetric formula. Dotted: the closed form for $\ell=1$ [Eq.~\eqref{eq:maxsat_single}] on the symmetric formula. Dashed: the limits of both for $n\to\infty$. The inset of (c) continues both curves to $n=10^5$.}
    \label{fig:maxsat}
\end{figure}

For our next demonstration, we follow the work of Montanaro and Zhou~\cite{montanaro2024quantum}. The authors construct families of optimization problems on which QAOA with a single layer finds the exact optimum with constant probability, while classical solvers appear to require exponential time. The evidence for an exponential quantum speedup is empirical, from testing the runtimes of leading general-purpose SAT and Max-SAT solvers, and the authors note that classical algorithms tailored to the construction may be faster. 
Recently, a direct attack of this type was provided in Ref.~\cite{finvzgar2026fault}.

Here we simulate the QAOA circuit approximately and sample the evolved state. We find that this simulation takes a time linear in the number of gates in the circuit, and our results show that it then requires only a constant factor more samples than the QAOA circuit executed on an ideal quantum computer. These numerical findings are further supported by an analytic guarantee in Appendix~\ref{app:maxsat_details}. Thus, we show that there is no exponential separation here even from a general-purpose classical simulation- namely one that approximates the action of the quantum circuit. 

The problems proposed in Ref.~\cite{montanaro2024quantum} are maximum satisfiability (Max-SAT) formulas built around a ``planted'' bitstring $s\in\{0,1\}^n$, which is the optimum to be found. In contrast to the sparse graphs above, they are dense, with $\Theta(n^k)$ clauses on at most $k$ bits each that couple every site to every other. Up to a random subset of clauses, the formula treats all bits alike, which makes the problems \textit{near-symmetric}, and its cost landscape has sub-optimal minima that lead local search away from $s$. We consider the two families on which all Max-SAT solvers tested in Ref.~\cite{montanaro2024quantum} scale exponentially, with $k=5$ and $k=6$, and refer to them as the 5-SAT and 6-SAT families (see Appendix~\ref{app:maxsat_details} for their construction).

On these problems, a single QAOA layer (that is, Eq.~\eqref{eq:qaoa} with $L=1$) returns $s$ with a probability that approaches a constant for large $n$. The reason is that, to leading order, the cost acts on each qubit as a field along $Z$ whose sign is set by the planted bitstring, and the circuit rotates every qubit onto $|s_i\rangle$. It thus prepares the product state $|s\rangle$ up to an interaction of strength $O(1/n)$ between every pair of qubits, which lowers the probability of $s$ from one to a constant.

We simulate the one-layer QAOA circuit on random instances of both families, at the angles of Ref.~\cite{montanaro2024quantum}. Since no geometry singles out particular patches, we use patchwork Pauli propagation with patches on all sets of at most $\ell$ qubits, for $\ell=1$, $2$, and $3$ with a context size of $\ell-1$. We then draw bitstrings with our sampling algorithm, evaluate the cost of every sample, and keep the one with the lowest cost, as one would with the samples from a quantum computer. This procedure uses neither the planted bitstring nor the symmetry of the formula.

Fig.~\ref{fig:maxsat}(a,b) shows that this simulation finds the planted bitstring in a time that grows polynomially with the number of qubits. 
We estimate this runtime via the actual simulation time, the actual time of sampling once and computing the clauses, and multiplying that the expected $1/\tilde p(s)$ times.  
Its growth agrees with the analytic scaling for $\ell=1$, shown by the dashed lines. Namely, for a $k$-SAT problem with $\ell=1$, updating each qubit
touched by a gate takes constant time, so for fixed $k$ the
propagation time is linear in the number of gates. In the two families studied here,
the gate count grows as $n^k$, giving the $n^5$ and $n^6$ scalings.
In practice, for 5-SAT with $\ell=1$, the estimated time to sample the planted bitstring on one CPU core grows from $2.5$ seconds at $n=28$ to $8.4$ seconds at $n=40$. Over the same range, the median runtime of
the fastest exact Max-SAT solver tested in
Ref.~\cite{montanaro2024quantum} grows from about $36$ minutes to
$12$ days. In contrast, at $n=100$, our estimated times are about $13$ minutes
for 5-SAT and $2.2$ hours for 6-SAT. For 6-SAT, the solver
benchmarks in Ref.~\cite{montanaro2024quantum} end at $n=24$,
below our smallest size of $n=28$.

We emphasize, however, that our samples are not accurate samples of the QAOA state due to the strongly approximated evolution and the short-context sampling. The probabilities $\tilde p(s)$ are significantly lower than those of the exact QAOA state [Fig.~\ref{fig:maxsat}(c,d)]. We expect to recover the exact probabilities only when $\ell$ approaches $n$, since the circuit couples every qubit to every other. Interestingly, however, the probabilities do not decay, and in fact grow with the number of qubits. For $\ell=1$, we prove that $\tilde{p}(s)$ stays above a constant for large $n$ on almost every instance (Proposition~\ref{prop:maxsat} in Appendix~\ref{app:maxsat_details}), as it does for the exact QAOA. We thus expect our sampler to require asymptotically only a constant factor more samples, about $2$ for the 5-SAT family [inset of Fig.~\ref{fig:maxsat}(c)] and about $240$ for the 6-SAT family. 
Larger patches raise the probability, but at the cost of significantly slowing down the evolution and sampling. Accordingly, the time to solution is shortest for $\ell=1$ at every size we consider.

Crucially, we reach the scaling that is linear in the number of gates without tailoring the classical algorithm to the problems. Fin\v{z}gar \emph{et al.}~\cite{finvzgar2026fault} showed that $s$ can be read directly from the signs of the single-qubit terms of the cost Hamiltonian. This direct attack is an algorithm of the tailored kind anticipated in Ref.~\cite{montanaro2024quantum}, and it presupposes knowing how the problems are built. In contrast, we simulate the QAOA circuit approximately, as we would for any other cost function, and sample from it. That single-qubit patches suffice here follows from the structure of the problems, but this structure is not input to our method. Our results thus show that the separation from general-purpose solvers does not extend to a general-purpose simulation of the quantum algorithm itself.

\subsection{Sample-based Krylov quantum diagonalization}\label{subsec:skqd}

\begin{figure}[t]
    \centering
    \includegraphics{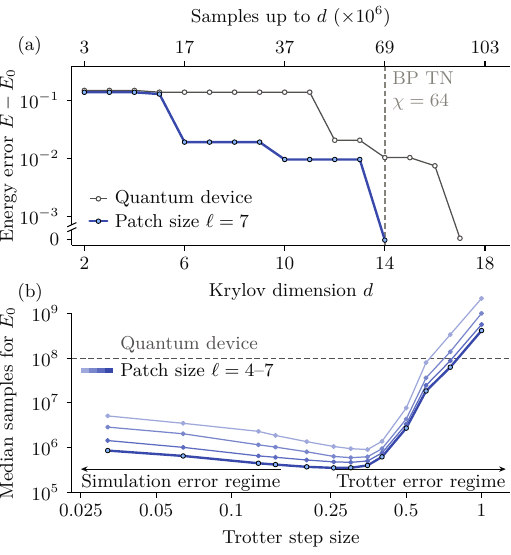}
    \caption{\textbf{Sample-based Krylov quantum diagonalization with classical samples.} (a) Energy error against the Krylov dimension $d$ for the circuits of Ref.~\cite{kirby2026skqd}, with as many samples from each circuit as the experiment took shots (top axis: samples up to $d$). Blue: median of eleven runs of our method with $\ell=7$. Grey: the device~\cite{kirby2026skqd}. Dashed line: the Krylov dimension from which a tensor-network simulation of the same circuits with belief propagation (BP TN) expects every support bitstring among the samples~\cite{kirby2026skqd}. Exact energies lie below the break of the axis. (b) Median number of samples for the exact energy, the same number from each of the 22 Krylov states, against the Trotter step of uncompressed first-order circuits, for $\ell=4$ to $7$ (light to dark). Dashed line: the shots after which the device reached the exact energy.}
    \label{fig:skqd}
\end{figure}

Sample-based Krylov quantum diagonalization (SKQD) is a framework that uses quantum computers to estimate the ground-state energy $E_0$ of a Hamiltonian $H$ from measured bitstrings~\cite{yu2025skqd}. A quantum computer evolves an initial state $|\psi_0\rangle$ under $H$ for $k=0,1,\dots,d-1$ time steps, for example, via Trotter decomposition circuits of $H$. The resulting $d$ states are sampled many times, and those samples are used to build a subspace in which to diagonalize $H$. As long as the initial state $|\psi_0\rangle$ has nonzero overlap with the ground state and that ground state is sufficiently sparse in the measurement basis, the ground-state energy can in principle be recovered from the subspace diagonalization. In any case, the lowest eigenvalue obtained in the subspace is an upper bound on $E_0$, and it equals $E_0$ once the measured bitstrings include all those on which the ground state is supported. Increasing the number $d$ of time-evolved states, called the Krylov dimension, adds bitstrings and can only lower this eigenvalue.

Kirby \emph{et al.}~\cite{kirby2026skqd} applied SKQD on an IBM quantum processor to a $49$-qubit Hamiltonian and compared their framework's performance against selected configuration interaction (SCI), a family of popular classical heuristics for estimating ground-state energies of quantum chemistry systems. SKQD reached the exact ground-state energy using measurements from the device, whereas four SCI methods did not. The authors, however, do not claim an advantage over all classical methods for estimating ground-state energy, such as the density-matrix renormalization group (DMRG), which can recover the ground state to numerical accuracy. Furthermore, tensor networks based on belief propagation (BP TNs) with bond dimension $\chi=64$ were employed to simulate the same circuits run on the quantum device, and they were expected to find all support bitstrings at a lower Krylov dimension and with fewer samples, although the sampling rate was reported as $\approx1$ per second.

In Fig.~\ref{fig:skqd}(a) we simulate the circuits published in Ref.~\cite{kirby2026skqd} (see Ref.~\cite{qatracker49qskqd}) using patchwork Pauli propagation and generate samples to estimate the ground-state energy within the SKQD framework. Using a patch size of up to $\ell=7$ on the connectivity graph, which is a union of the circuit's heavy-hex connectivity and the interaction graph of the Hamiltonian, we recover the exact ground-state energy at a median Krylov dimension of $d=14$, the one expected for the BP TN. Crucially, virtually all of the time to simulate and sample goes into evolving the patchwork state under the circuit (for example, approximately two minutes with $16$ CPU threads for one circuit at $d=14$), after which we draw over $10^7$ samples per second. By way of comparison the experiment in Ref.~\cite{kirby2026skqd} collected $1.33\times10^8$ shots in $19$ hours of quantum processor runtime, averaging approximately $1.9\times10^3$ shots per second. While newer devices are now reporting faster rates (e.g. $10^5$ shots per second for a simple circuit in Ref.~\cite{haas2026ibm}) this is still a couple of orders of magnitude slower than our sampler.

Next we use our sampler to explore the SKQD framework and how Trotter errors affect its sample efficiency. Fig.~\ref{fig:skqd}(b) showcases the number of samples we would expect to require as a function of the Trotter step size given the same target states at each Krylov dimension (here $d=21$; see Appendix~\ref{app:skqd_details}). The number of required samples increases sharply after a Trotter step size of about $0.3$, which is above the device value of about $0.26$. 

By increasing our patch size from $\ell=4$ to $\ell=7$, we improve sample efficiency by about one order of magnitude, providing evidence that SKQD rewards accurate simulation and sampling schemes. In the short-Trotter-step regime, closure errors accumulate over more gates, making simulation error the dominant source of error; thus, we observe an optimum at larger Trotter step values. We hope this motivates a more detailed numerical study of SKQD and, eventually, the use of quantum computers as potentially more accurate backends for the task.

\section{Discussion}\label{sec:discussion}

In this work, we present an algorithm for sampling from quantum states based on a representation of quantum states in the Pauli basis. It is autoregressive, provably efficient, and samples from locally re-normalized probabilities in approximate states. 
Importantly, we show that accurate sampling from quantum states does not require a globally accurate representation of the state, as the error splits into the error of reduced states plus the conditional mutual information (CMI) of the measurement outcomes. 
We demonstrate our algorithm in the context of three recent works on sample-based quantum algorithms: the QAOA warm-start heuristic in Ref.~\cite{he2026rwsqaoa} up to $10^5$ qubits, the near-symmetric Max-SAT problem in Ref.~\cite{montanaro2024quantum}, and sample-based Krylov quantum diagonalization (SKQD) in Ref.~\cite{kirby2026skqd}. In all cases, sampling is exceptionally fast, with rates routinely in the thousands or millions per second.

Our results highlight that, for states with sufficiently low CMI, sampling from accurate reduced states can suffice. The warm-started QAOA states make this concrete. On graphs of a thousand qubits, where we can compare with the exact distribution, their CMI drops quickly with the context size, so that samples drawn from reduced states on a few qubits remain accurate for the state as a whole. As Ref.~\cite{rudolph2026support}~shows, CMI can quantify \textit{spatial Markovianity}. It is a fundamentally different resource from those that limit established classical samplers, such as the low entanglement required by tensor networks~\cite{ferris2012perfect, rudolph2025simulating} or the tractability of the sign problem in quantum Monte Carlo~\cite{troyer2005computational}.

It is also conceivable that our algorithm could be used to classically sample from instantaneous quantum polynomial-time (IQP) circuits from classically computed expectation values~\cite{recio2025train, herrero2025born} (see Appendix~\ref{app:mnist}, where we sample from MNIST with finite Pauli moments) or to employ stand-alone quantum-inspired machine learning models for generative tasks~\cite{han2018unsupervised}.
The search for quantum advantage in these settings will therefore
benefit from both developing effective classical samplers and
identifying the conditions under which they fail~\cite{crognaletti2026train,
kurkin2026towards,dunjko2026benchmarking,ponce2026raising}.

Our work, together with the companion paper Ref.~\cite{rudolph2026support}, suggests that classical sampling from quantum states may not be as insurmountable as commonly believed if the state of interest exhibits suitable structure. The methods presented here represent an addition to the classical simulation toolbox, which can be used to study quantum algorithms and challenge upcoming quantum devices.

\begin{acknowledgments}
MM acknowledges support of the NCCR MARVEL, a National Centre of Competence in Research, funded by the Swiss National Science Foundation (grant number 205602). MM and MMW acknowledge support from the National Science Foundation under grant no.~2611810. ZH acknowledges support from the Sandoz Family Foundation-Monique de Meuron program for Academic Promotion. MSR acknowledges funding from the 2024 Google PhD Fellowship and the Swiss National Science Foundation [grant number 200021-219329]. 
\end{acknowledgments}

\medskip
\section*{Code Availability Statement}
The code used throughout this work is openly available as \texttt{PatchworkPropagation.jl} on GitHub~\cite{rudolph2026patchworkpropagation}. It is built on top of the open-source Julia libraries \texttt{PauliPropagation.jl}~\cite{rudolph2025pauli} and \texttt{MajoranaPropagation.jl}~\cite{d2025majorana}. 

\medskip
\section*{AI Usage Statement}
The authors acknowledge the use of generative AI tools (Claude, ChatGPT). They used these tools for literature searches (particularly through the ChatGPT for Academic Researchers program), implementing high-performance code, building understanding, improving and extending the theoretical results, and formatting equations and figures. The authors reviewed, verified, and revised all AI-assisted content and take full responsibility for the content of this work.

\bibliography{quantum,references}

\appendix

\section{Preliminaries and notation}\label{app:prelim}
This appendix reviews the notation and the preliminaries used in the main text and in the remaining appendices. Table~\ref{tab:notation} collects the symbols. The paragraphs below define bitstrings, their distributions and the measures of distance and information between distributions, and show how the Pauli coefficients of the state give the marginal distribution of any subset of qubits.

\begin{table*}[t]
\caption{Notation used in the main text and in the appendices.}\label{tab:notation}
\hrule
\begin{list}{}{%
    \setlength{\labelwidth}{6.4em}%
    \setlength{\labelsep}{0.6em}%
    \setlength{\leftmargin}{7em}%
    \setlength{\rightmargin}{0pt}%
    \setlength{\topsep}{4pt}%
    \setlength{\itemsep}{1pt}%
    \setlength{\parsep}{0pt}%
    \renewcommand{\makelabel}[1]{#1\hfil}}
\item[{$[k]$}] The set $\{1,\dots,k\}$.
\item[{$x$, $x_A$, $x_{<j}$}] A bitstring $x_1\cdots x_n\in\{0,1\}^n$; its restriction to $A\subseteq[n]$; its restriction to $[j-1]$.
\item[{$\rho$, $\rho_A$}] The state; its reduced state on $A\subseteq[n]$.
\item[{$\trho$, $\trho_A$}] The approximate state, Eq.~\eqref{eq:trho}; its reduced state on $A$.
\item[{$c_P$, $\tilde c_P$}] The coefficient $\Tr[P\rho]$ of the Pauli string $P$, Eq.~\eqref{eq:rho_pauli_expansion}; its approximation held by the representation.
\item[{$\mathcal S$}] The set of Pauli strings stored by the approximate state $\trho$.
\item[{$Z_S$}] $\prod_{i\in S}Z_i$, with $Z_\emptyset=I$.
\item[{$M_Z$}] The number of stored diagonal strings.
\item[{$\ell$}] The patch size of the representation $\trho$.
\item[{$p$, $p(x_A)$, $p_A$}] The Born distribution of $\rho$; its marginal on $A$, Eq.~\eqref{eq:marginal}; this marginal as a function on $\{0,1\}^A$.
\item[{$p(\cdot\given z)$}] The conditional distribution of a bit given the values $z$ of its context.
\item[{$q(x_A)$, $q_A$}] The quasi-marginal of $\trho$ on $A$, Eq.~\eqref{eq:quasi_marginal}; this quasi-marginal as a function on $\{0,1\}^A$.
\item[{$C_j$, $A_j$, $D$}] The context of qubit $j$; the set $C_j\cup\{j\}$; the maximum context size.
\item[{$\tp$}] The distribution sampled by Algorithm~\ref{algo:sampling}, Eq.~\eqref{eq:sampling-output}.
\item[{$\pM$}] The Markov approximation of $p$, Eq.~\eqref{eq:pM}.
\item[{$\lambda_j$, $I_j$}] The local error of qubit $j$, Eq.~\eqref{eq:lambda}; its conditional mutual information, Eq.~\eqref{eq:sampling-cmi}.
\item[{$L_j$}] The state error of qubit $j$, Eq.~\eqref{eq:sampling-conditional-error}.
\item[{$\varepsilon$, $\mathcal{N}(\trho)$}] The truncation error $\|\rho-\trho\|_1$; the spectral negativity of $\trho$, Eq.~\eqref{eq:negativity}.
\end{list}
\hrule
\end{table*}

\paragraph{Bitstrings and their distributions.}
A bitstring $x=x_1x_2\cdots x_n\in\{0,1\}^n$ is a sequence of $n$ bits, one for each qubit. It records the outcome of measuring all the qubits in the computational basis, with $x_i=b$ if qubit $i$ is found in the state $|b\rangle$. For a set of qubits $A\subseteq[n]$, $x_A\in\{0,1\}^A$ denotes the bits of the qubits in $A$. The Born distribution $p(x)=\Tr[|x\rangle\langle x|\rho]$ of Eq.~\eqref{eq:sampling-born} gives the probability of each bitstring, and its marginal $p_A(y)\coloneqq\sum_{x:\,x_A=y}p(x)$ gives the probability that the bits in $A$ take the values $y$. Where the argument identifies the set, as in the main text, we write $p(x_A)$ for $p_A(x_A)$, and likewise $q(x_A)$ for the quasi-marginals $q_A$ of the approximate state $\trho$, Eq.~\eqref{eq:quasi_marginal}. For disjoint sets of qubits $S$ and $C$, the probability that the bits in $S$ take the values $y$, given that those in $C$ take the values $z$, is $p(y\given z)\coloneqq p_{S\cup C}(y,z)/p_C(z)$, defined whenever $p_C(z)>0$.

\paragraph{Distances and information measures.}
For an operator $A$, $\|A\|_1\coloneqq\Tr\sqrt{A^\dagger A}$ is the trace norm, the sum of its singular values. For distributions $u$ and $v$ on $\{0,1\}^n$, $\TV(u,v)\coloneqq\frac12\sum_x|u(x)-v(x)|$ is the total variation distance and $\KL(u\|v)\coloneqq\sum_xu(x)\log[u(x)/v(x)]$ is the relative entropy, also called the Kullback--Leibler divergence (KLD). The two are related by Pinsker's inequality, $\TV(u,v)\le\sqrt{\KL(u\|v)/2}$~\cite{cover1999elements}. 

For a qubit $j$ and two disjoint sets of qubits $S$ and $C$ that do not contain $j$, the conditional mutual information~\cite{cover1999elements} between the bit $x_j$ and the bits $x_S$, given the bits $x_C$, is
\begin{equation}\label{eq:cmi}
    I(x_j;x_S\,|\,x_C)\coloneqq\!\sum_zp_C(z)\!\sum_{b,y}\!p(b,y\given z)\log\frac{p(b,y\given z)}{p(b\given z)\,p(y\given z)},
\end{equation}
where $b$, $y$ and $z$ run over the values of $x_j$, $x_S$ and $x_C$ with $p_C(z)>0$ and $p(b,y\given z)>0$. As in $p(x_A)$, the arguments of $I$ name the bits and not their values, so that the conditional mutual information is a property of the distribution $p$. It is the mutual information between $x_j$ and $x_S$ in the distribution conditioned on the values of $x_C$, averaged over these values, and for $C=\emptyset$ it reduces to the mutual information $I(x_j;x_S)$. Equivalently, $I(x_j;x_S\,|\,x_C)=H(x_j\given x_C)-H(x_j\given x_{S\cup C})$, where $H(x_j\given x_C)\coloneqq-\sum_zp_C(z)\sum_bp(b\given z)\log p(b\given z)$ is the conditional Shannon entropy of the bit $x_j$ given the bits $x_C$. The conditional mutual information is nonnegative, and it vanishes if and only if $x_j$ and $x_S$ are conditionally independent given $x_C$, that is, if $p(b,y\given z)=p(b\given z)\,p(y\given z)$ for all $b$ and $y$ and every $z$ with $p_C(z)>0$. Equivalently, $p(b\given y,z)=p(b\given z)$ whenever $p_{S\cup C}(y,z)>0$, so that once the bits in $C$ are known, the bits in $S$ carry no further information about bit $j$. When $S$ and $C$ overlap, as in Eq.~\eqref{eq:sampling-cmi}, the bits of $S$ that belong to $C$ are already given, and $I(x_j;x_S\,|\,x_C)$ stands for $I(x_j;x_{S\setminus C}\,|\,x_C)$. 

\paragraph{Marginals from Pauli coefficients.}
For a single qubit and $b\in\{0,1\}$, $|b\rangle\!\langle b|=\frac12[I+(-1)^bZ]$, where $I$ is the $2\times2$ identity and $Z$ the Pauli $Z$ matrix. For a set of qubits $B$ and values $y\in\{0,1\}^B$, the projector $|y\rangle\!\langle y|_B\otimes I$ onto these values is the product of the one-qubit projectors $|y_i\rangle\!\langle y_i|$ of the qubits $i\in B$, and it acts as the identity $I$ on the other $n-|B|$ qubits, whose space has dimension $2^{n-|B|}$. Multiplying out this product gives
\begin{equation}
    |y\rangle\!\langle y|_B\otimes I=2^{-|B|}\sum_{S\subseteq B}(-1)^{\sum_{i\in S}y_i}\,Z_S ,
\end{equation}
where $S$ runs over the subsets of $B$, and $Z_S$ acts as $Z$ on the qubits of $S$ and as the identity on all other qubits. Inserting this expansion into $p_B(y)=\Tr[(|y\rangle\!\langle y|_B\otimes I)\rho]$ and using the definition $c_{Z_S}\coloneqq\Tr[Z_S\rho]$ of Eq.~\eqref{eq:rho_pauli_expansion} gives
\begin{equation}\label{eq:marginal}
    p_B(y)=2^{-|B|}\sum_{S\subseteq B}(-1)^{\sum_{i\in S}y_i}\,c_{Z_S} .
\end{equation}
The marginal on $B$ thus depends only on the $2^{|B|}$ coefficients $c_{Z_S}$ with $S\subseteq B$. The coefficients of all other Pauli strings, those that contain $X$ or $Y$ on some qubit or $Z$ on a qubit outside $B$, do not enter it.

Each subset $S\subseteq B$ corresponds to the bitstring $s\in\{0,1\}^B$ with $s_i=1$ for $i\in S$ and $s_i=0$ otherwise. The sum in the exponent of Eq.~\eqref{eq:marginal} is then $\sum_{i\in S}y_i=\sum_{i\in B}s_iy_i$, which we denote $s\cdot y$, and the formula becomes $p_B(y)=2^{-|B|}\sum_s(-1)^{s\cdot y}c_{Z_S}$. Up to the factor $2^{-|B|}$, the marginals are thus the Walsh--Hadamard transform of the coefficients, where the Walsh--Hadamard transform $\mathcal W$ maps a function $f$ on $\{0,1\}^m$ to the function
\begin{equation}\label{eq:wht}
    (\mathcal Wf)(y)\coloneqq\sum_{s\in\{0,1\}^m}(-1)^{s\cdot y}f(s),\qquad y\in\{0,1\}^m,
\end{equation}
here with $m=|B|$ and $f(s)=c_{Z_S}$. Evaluating Eq.~\eqref{eq:wht} directly takes $4^m$ operations, since each of the $2^m$ values of $y$ is a sum of $2^m$ terms. The transform can instead be applied one bit at a time, in $O(m\,2^m)$ operations, because the matrix of $\mathcal W$ is the tensor product of $m$ copies of the $2\times2$ matrix with rows $(1,1)$ and $(1,-1)$. The same formula with the coefficients $\tilde c_{Z_S}$ of the approximate state $\trho$ gives the quasi-marginals $q_B$. For a measurement in another product basis $\{U|x\rangle\}$ with $U=\bigotimes_iU_i$, the coefficients $c_{Z_S}$ are replaced by the expectation values of the operators $UZ_SU^\dagger$, for instance, of the strings $\prod_{i\in S}X_i$ in the $X$ basis. These are combinations of strings with the same support, which $\trho$ also holds.

\section{The sampling algorithm}\label{app:algorithm}

This appendix states the sampling algorithm of Section~\ref{subsec:representation} in full, for any approximate state $\trho$ [Eq.~\eqref{eq:trho}] and any choice of contexts. As in the main text, the sites are labeled in the order in which they are drawn, and the context of site $j$ is a set $C_j\subseteq\{1, \dots,j-1\}$ of earlier sites.

The algorithm accesses the state only through its \textit{quasi-marginals}
\begin{equation}\label{eq:quasi_marginal}
    q(x_A)\coloneqq\Tr\big[|x_A\rangle\langle x_A|\,\trho\big],
\end{equation}
where $x_A$ denotes the bits on a set $A$ of sites, and the projector acts as the identity on all other sites. By Eq.~\eqref{eq:marginal}, $q(x_A)$ is a signed sum of the diagonal coefficients $\tilde c_{Z_S}$ with $S\subseteq A$, and it equals the marginal $p(x_A)$ when these coefficients are exact.

\begin{samplingalgorithm}[Sampling from an approximate state]
\label{algo:sampling}
For each site $j=1,\dots,n$ in turn, perform the following steps:
\begin{enumerate}
    \renewcommand{\labelenumi}{(\roman{enumi})}
    \item Prepare the conditioned state $\trho^{(j)}$
    \begin{equation}\label{eq:conditioned_state}
        \trho^{(j)}=\Tr_{<j}\big[|x_{C_j}\rangle\langle x_{C_j}|\,\trho\big]
    \end{equation}
    conditioned on the already sampled bits $x_{C_j}$ of the context $C_j$, where $\Tr_{<j}$ is the partial trace over the sites $1,\dots,j-1$.
    For $j=1$, the conditioned state is $\trho$ itself.
    \item Compute the quasi-marginals for $x_j=0$ and $x_j=1$ as local expectation values,
    \begin{equation}\label{eq:readout}
        q(x_{C_j},x_j)=\Tr\big[|x_j\rangle\langle x_j|\,\trho^{(j)}\big].
    \end{equation}
    \item Sample bit $x_j$ with probability
    \begin{equation}\label{eq:conditional}
        \tp(x_j\given x_{C_j})\coloneqq\frac{|q(x_{C_j},x_j)|}{|q(x_{C_j},0)|+|q(x_{C_j},1)|}.
    \end{equation}
\end{enumerate}
\end{samplingalgorithm}
This algorithm produces bitstrings $x$ with the probability $\tp(x)$ of Eq.~\eqref{eq:sampling-output}, which can be computed on the fly with practically no added cost. If both quasi-marginals of a step are zero, the ratio in Eq.~\eqref{eq:conditional} is undefined, and we draw the two outcomes with equal probability.

Steps (i) and (ii) are efficient because the combination of applying a local projector and subsequently tracing that site out cannot increase the number of strings. Since $|x_i\rangle\langle x_i|=\frac12[I+(-1)^{x_i}Z_i]$, every string with $I$ or $Z$ on site $i$ is mapped to one string on the remaining sites, and every string with $X$ or $Y$ on site $i$ is removed. The multi-site case remains efficient by projecting and tracing out each site one by one, given that computational basis projectors factorize. The conditioned state thus enters step (ii) only through the diagonal coefficients $\tilde c_{Z_S}$ with $S\subseteq A_j$, where $A_j=C_j\cup\{j\}$, and Eq.~\eqref{eq:marginal} with these coefficients gives the two quasi-marginals directly.

With full context, $C_j=[j-1]$, the conditioned state is
\begin{equation}
    \trho^{(j)}=\Tr_{<j}\big[|x_{<j}\rangle\langle x_{<j}|\,\trho\big],
\end{equation}
which follows from that of step $j-1$ by projecting and tracing out one more site. The quasi-marginals of step (ii) are then $q(x_{<j},x_j)$, those of the first $j$ sites. With this choice, steps (i) and (ii) follow existing autoregressive samplers, such as those of matrix product states~\cite{ferris2012perfect} and of neural networks~\cite{larochelle2011nade, vandenoord2016pixel, sharir2020deep, Hibat_Allah2020RNNs}, whose conditional probabilities are valid by construction. With exact coefficients, the quasi-marginals are true marginals and the algorithm samples exactly from $p$. However, an approximate state conditioned on drawn bits is in general not positive semidefinite, and its quasi-marginals can be negative. Step (iii) thus implements local normalizations by the absolute value of the quasi-marginals.

With shorter contexts, the conditioned state need not be formed explicitly, since step (ii) only reads the $2^{|A_j|}$ diagonal coefficients on $A_j$. In the patchwork representation, the patch size $\ell$ limits the Pauli weight of the stored strings. We therefore choose every $A_j$ within a patch, conditioning on the sites closest to $j$ among those drawn before it, so that $D\le\ell-1$. The patch size thus plays two roles: It defines how accurately the reduced states are evolved, and it bounds the context that the sampler can use. Appendix~\ref{app:cost} counts the operations of both variants.

\section{Proof of Theorem~\ref{thm:cost}}\label{app:cost}

This appendix proves Theorem~\ref{thm:cost} and describes the refinements mentioned after it. We count as one operation reading a stored diagonal string, computing its sign, and adding its coefficient to a sum, and we assume that the $M_Z$ diagonal strings that $\trho$ stores are listed separately from the others.
\begin{proof}
At step $j$, Algorithm~\ref{algo:sampling} computes the two quasi-marginals $q(x_{C_j},b)$ with $b\in\{0,1\}$ and sets $x_j$ with one random number, where $C_j=[j-1]$ for full contexts. By Eq.~\eqref{eq:marginal}, applied to $\trho$ and the set $A_j$, these quasi-marginals are sums over the stored diagonal strings $Z_S$ supported on $A_j$, each with the sign $(-1)^{\sum_{i\in S}x_i}$ set by the bits on its support. The conditioned state of step (i) thus enters only through these sums, and the stored coefficients are only read.

\emph{Part (i).} Here $A_j=[j]$. In the sum of Eq.~\eqref{eq:marginal} for this set, separating the strings that act on qubit $j$ from those that do not gives
\begin{equation}\label{eq:prefix_update}
    2^{j}q(x_{<j},b)=2^{j-1}q(x_{<j})+(-1)^b\,U_j,
\end{equation}
where $U_j\coloneqq\sum_{S\subseteq[j-1]}(-1)^{\sum_{i\in S}x_i}\,\tilde c_{Z_{S\cup\{j\}}}$ collects the stored diagonal strings whose last qubit is $j$. The first term is the quasi-marginal of the bits drawn so far that step $j-1$ computed, and $q(x_{<1})=\tilde c_I=1$. Step $j$ thus reuses the conditioned state of step $j-1$ through this quasi-marginal and reads only the strings in $U_j$. Since every string has one last qubit, the $n$ steps read each stored diagonal string once, after one pass that groups the strings by their last qubit. This gives $O(n+M_Z)$ operations.

\emph{Part (ii).} Here every context has at most $D$ qubits, so that $|A_j|\le D+1$. One pass over the $M_Z$ stored diagonal strings, which keeps those supported on $A_j$, gives both quasi-marginals of step $j$. Alternatively, we look up the at most $2^{|A_j|}\le2^{D+1}$ coefficients $\tilde c_{Z_S}$ with $S\subseteq A_j$ directly, assuming each stored coefficient is accessed in constant time. Choosing the cheaper of the two ways at each of the $n$ steps gives $O(n\min\{M_Z,2^{D}\})$ operations.
\end{proof}

Part (ii) gives the cost of a sample when its quasi-marginals are computed anew at every step. When many samples are drawn with contexts of at most $D$ qubits, the conditional probabilities can instead be computed once, for all values of the contexts, and reused for every sample. For qubit $j$, applying the Walsh--Hadamard transform~\eqref{eq:wht} to the coefficients $\tilde c_{Z_S}$ with $S\subseteq A_j$ as in Eq.~\eqref{eq:marginal} takes $O(|A_j|\,2^{|A_j|})$ operations and yields the quasi-marginals of $A_j$ for all values of its bits. Normalizing them as in Eq.~\eqref{eq:conditional} gives the conditional probabilities of the qubit for each of the $2^{|C_j|}$ values of its context, which are stored. This one-time step takes $O(nD\,2^D)$ time and $O(n\,2^D)$ memory for all qubits.

To draw a sample, the qubits are visited in order. For each qubit $j$, the values $z=x_{C_j}$ of the bits of its context, which have already been drawn, are read as the binary digits of an integer between $0$ and $2^{|C_j|}-1$. This integer points to the stored conditional probability $\tp(x_j=1\given z)$, and one random number then sets $x_j$, for a total of $O(nD)$ bit reads per sample. Drawing $N$ samples thus costs $O(nD\,2^D+N\,nD)$ operations in total, against the $O(N\,n\min\{M_Z,2^{D}\})$ operations on Pauli strings of part (ii).

The algorithm can also evaluate the probability $\tp(x)$ with which it would produce a given bitstring $x$, for instance one drawn from another source. It runs the same steps, using each bit from $x$ instead of drawing it, and multiplies the $n$ conditional probabilities in Eq.~\eqref{eq:conditional}. The cost is thus the same as for drawing a sample, in parts (i) and (ii) and with the stored conditional probabilities.

\section{Proof of Theorem~\ref{thm:global}}\label{app:global}

In this appendix we prove Theorem~\ref{thm:global}, in a slightly sharper form that also involves the negative eigenvalues of $\trho$. The proof combines two observations. First, the quasi-probabilities of the approximate state are close to the true probabilities whenever the approximate state is close to the true state. Second, Algorithm~\ref{algo:sampling} with full contexts never outputs a bitstring with a probability larger than the absolute value of its quasi-probability.

Throughout this appendix, we assume that the approximate state $\trho$ of Eq.~\eqref{eq:trho} is Hermitian with $\Tr\trho=1$, as is the case when its coefficients $\tilde c_P$ are real and $\tilde c_I=1$. Its quasi-probabilities $q(x)\coloneqq\langle x|\trho|x\rangle$, the quasi-marginals of Eq.~\eqref{eq:quasi_marginal} on all $n$ qubits, are real and sum to one, but some can be negative. We call $\varepsilon\coloneqq\|\rho-\trho\|_1$ the truncation error of $\trho$, and define its spectral negativity as
\begin{equation}\label{eq:negativity}
    \mathcal{N}(\trho)\coloneqq\tfrac12\big(\|\trho\|_1-1\big)=\sum_{\mu_i<0}|\mu_i|,
\end{equation}
where $\{\mu_i\}$ are the eigenvalues of $\trho$.

The quasi-probabilities are the diagonal entries of $\trho$ in the computational basis, whereas $\varepsilon$ and $\mathcal{N}(\trho)$ are defined through trace norms. The following fact relates diagonal entries to trace norms.

\begin{lemma}[Diagonal entries]\label{lem:diagonal}
For every Hermitian operator $A$ on $n$ qubits, $\sum_x|\langle x|A|x\rangle|\le\|A\|_1$.
\end{lemma}
\begin{proof}
Let $\mu_i$ be the eigenvalues of $A$ and $|v_i\rangle$ the corresponding orthonormal eigenvectors. Each diagonal entry $\langle x|A|x\rangle=\sum_i\mu_i\,|\langle x|v_i\rangle|^2$ is a weighted average of the eigenvalues, in which positive and negative eigenvalues can cancel. By the triangle inequality and $\sum_x|\langle x|v_i\rangle|^2=1$,
\begin{equation}
    \sum_x\big|\langle x|A|x\rangle\big|\le\sum_i|\mu_i|\sum_x|\langle x|v_i\rangle|^2=\sum_i|\mu_i|=\|A\|_1 ,
\end{equation}
where the last equality holds because the singular values of a Hermitian operator are the absolute values of its eigenvalues.
\end{proof}

Applied to $A=\trho-\rho$ and to $A=\trho$, Lemma~\ref{lem:diagonal} gives
\begin{align}
    \sum_x|q(x)-p(x)|&\le\varepsilon,\label{eq:quasi_close}\\
    \|q\|_1\coloneqq\sum_x|q(x)|&\le\|\trho\|_1=1+2\mathcal{N}(\trho) .\label{eq:quasi_norm}
\end{align}
The first inequality says that the quasi-probabilities are as close to the true probabilities as $\trho$ is to $\rho$. The second limits how negative they can be. Since the quasi-probabilities sum to one, $\|q\|_1$ exceeds one by twice the sum of the absolute values of the negative ones, which is therefore at most $\mathcal{N}(\trho)$. Finally, the triangle inequality gives $\|\trho\|_1\le\|\rho\|_1+\|\trho-\rho\|_1=1+\varepsilon$, that is,
\begin{equation}\label{eq:neg_eps}
    2\mathcal{N}(\trho)\le\varepsilon .
\end{equation}

At step $j$, Algorithm~\ref{algo:sampling} with full contexts reads the quasi-marginals $q(x_{\le j})=q(x_{<j},x_j)$ of the first $j$ qubits, Eq.~\eqref{eq:quasi_marginal}, which are the sums of the quasi-probabilities $q(x)$ over the remaining bits. Summing over bit $j$ as well therefore gives
\begin{equation}\label{eq:consistency}
    q(x_{<j})=q(x_{<j},0)+q(x_{<j},1),
\end{equation}
with $q(x_{<1})\coloneqq1$ for $j=1$. Thus, the denominator of Eq.~\eqref{eq:conditional} is at least $|q(x_{<j})|$, with equality when the two terms on the right-hand side have the same sign, in which case step $j$ follows the chain rule.

\begin{lemma}[Domination]\label{lem:domination}
Let $\tp(x_{\le j})$ be the probability that Algorithm~\ref{algo:sampling} with full contexts draws the first $j$ bits $x_{\le j}$. Then $\tp(x_{\le j})\le|q(x_{\le j})|$ for every $j$. In particular, $\tp(x)\le|q(x)|$ for every bitstring $x$.
\end{lemma}
\begin{proof}
We proceed by induction on $j$. Suppose that the claim holds for the first $j-1$ bits, as it does for $j=1$ with $\tp(x_{<1})\coloneqq1$. Then
\begin{equation}
    \begin{split}
    \tp(x_{\le j})&=\tp(x_{<j})\,\frac{|q(x_{\le j})|}{|q(x_{<j},0)|+|q(x_{<j},1)|}\\
    &\le\frac{|q(x_{<j})|}{|q(x_{<j},0)|+|q(x_{<j},1)|}\,|q(x_{\le j})|\le|q(x_{\le j})| .
    \end{split}
\end{equation}
The equality is Eq.~\eqref{eq:conditional}, the first inequality is the claim for the first $j-1$ bits, and the second is the triangle inequality applied to Eq.~\eqref{eq:consistency}. If the denominator vanishes, then $q(x_{<j})=0$ and hence $\tp(x_{<j})=0$, so that the algorithm never reaches this case.
\end{proof}

\begin{theorem}[Detailed form of Theorem~\ref{thm:global}]\label{thm:full}
The distribution $\tp$ of Eq.~\eqref{eq:sampling-output}, from which Algorithm~\ref{algo:sampling} samples with full contexts, satisfies
\begin{equation}\label{eq:full_bound}
    \TV(p,\tp)\le\frac{\varepsilon}{2}+\mathcal{N}(\trho)\le\varepsilon .
\end{equation}
\end{theorem}
\begin{proof}
We compare $p$ and $\tp$ through the absolute values of the quasi-probabilities. By the triangle inequality,
\begin{equation}
    \sum_x|p(x)-\tp(x)|\le\sum_x\big|p(x)-|q(x)|\big|+\sum_x\big[|q(x)|-\tp(x)\big] .
\end{equation}
The second sum needs no absolute values because $\tp(x)\le|q(x)|$ (Lemma~\ref{lem:domination}). Since the algorithm draws every bit from a normalized conditional probability, $\tp$ is a probability distribution and $\sum_x\tp(x)=1$. The second sum is thus $\sum_x|q(x)|-1=\|q\|_1-1$, which is at most $2\mathcal{N}(\trho)$ by Eq.~\eqref{eq:quasi_norm}. In the first sum, $|p(x)-|q(x)||\le|p(x)-q(x)|$ because $p(x)\ge0$, so that this sum is at most $\varepsilon$ by Eq.~\eqref{eq:quasi_close}. Dividing by two gives the first inequality of Eq.~\eqref{eq:full_bound}, and Eq.~\eqref{eq:neg_eps} gives the second.
\end{proof}

The first term, $\varepsilon/2$, is the error that a measurement of $\trho$ itself could have if $\trho$ were a valid state, by Eq.~\eqref{eq:quasi_close}, and the second, $\mathcal{N}(\trho)$, is the price of the negative quasi-probabilities, which vanishes when $\trho$ is positive semidefinite. The proof relies on full contexts through Eq.~\eqref{eq:consistency}, so the bound does not extend to shorter contexts, where the error also contains the CMI term of Theorem~\ref{thm:sampling-reduced-states}.

A related procedure from Ref.~\cite{bremner2017achieving} draws bits one at a time from the same quasi-marginals and, whenever one is negative, takes the other bit. It samples from a distribution $p'$ with $\TV(p,p')\le2\delta/(1-\delta)$ whenever $\sum_x|q(x)-p(x)|\le\delta<1$ (Lemma~10 of that reference), a condition that holds with $\delta=\varepsilon$ by Eq.~\eqref{eq:quasi_close} when $\varepsilon<1$.

\subsection*{The truncation error of pure states}\label{app:global_error}

Theorem~\ref{thm:full} is informative only when $\varepsilon$ is small, which is not the case for the compact approximations of pure states used in this work, such as the patchwork representations of Section~\ref{subsec:states}. Let $\mathcal S$ be the set of Pauli strings that $\trho$ stores, so that $\tilde c_P=0$ for $P\notin\mathcal S$. The trace norm of an operator $A$ is at least $(\Tr A^\dagger A)^{1/2}$, and distinct Pauli strings are orthogonal, so that $\varepsilon^2\ge\Tr[(\rho-\trho)^2]=2^{-n}\sum_P(c_P-\tilde c_P)^2$. Keeping only the strings that $\trho$ omits gives
\begin{equation}\label{eq:eps_lower}
    \varepsilon^2\ge2^{-n}\sum_{P\notin\mathcal S}c_P^2\ge\Tr\rho^2-2^{-n}|\mathcal S|,
\end{equation}
where the last step uses $\Tr\rho^2=2^{-n}\sum_Pc_P^2$ and $|c_P|\le1$. For a pure state, $\Tr\rho^2=1$, and $\varepsilon$ is thus close to one or larger whenever $\trho$ stores far fewer than $2^n$ strings, however accurate the stored coefficients are.

As an example, take the product state $\rho=|0\rangle\!\langle0|^{\otimes n}$ and the approximate state that stores only the identity and the single-qubit strings $Z_j$, with their exact coefficients, $\trho=2^{-n}(I+\sum_jZ_j)$. Since $\langle x|Z_j|x\rangle=(-1)^{x_j}$, its quasi-probabilities are $q(x)=2^{-n}[1+\sum_j(-1)^{x_j}]=2^{-n}(n+1-2|x|)$, where $|x|$ is the number of ones in $x$. Both states are diagonal in the computational basis, so that $\varepsilon=\sum_x|p(x)-q(x)|$ and $\mathcal{N}(\trho)$ is the sum of the absolute values of the negative $q(x)$. Already for $n=3$, $\varepsilon=3/2$ and $\varepsilon/2+\mathcal{N}(\trho)=1$. Both quantities equal $\|q\|_1$ up to a constant of at most one, and $\|q\|_1$ is the average of $|1+\sum_j(-1)^{x_j}|$ over all bitstrings, which grows as $\sqrt{2n/\pi}$ for large $n$, as for a sum of $n$ random signs. Thus, for $ n\ge3$, the bound in Theorem~\ref{thm:full} is at least 1, the largest value a total variation distance can take, and is not informative for this approximate state.

With full contexts, Algorithm~\ref{algo:sampling} indeed fails on this example. As long as only zeros have been drawn, the two quasi-marginals of step $j$ are $2^{-j}(j+1)$ for $x_j=0$ and $2^{-j}(j-1)$ for $x_j=1$. The algorithm thus draws $x_j=1$ with probability $(j-1)/(2j)$, whereas the true probability is zero, and $\TV(p,\tp)=1-(n+1)2^{-n}$ approaches one as $n$ grows. With empty contexts, in contrast, the algorithm reads only the one-qubit quasi-marginals, which are exact, and samples exactly from $p$.

\section{Proof of Theorem~\ref{thm:sampling-reduced-states}}\label{app:proof}

Both parts of the proof compare three distributions, each a product of conditional probabilities,
\begin{align}
    p(x)&=\prod_{j=1}^np(x_j\given x_{<j}),\notag\\
    \pM(x)&=\prod_{j=1}^np(x_j\given x_{C_j}),\label{eq:pM}\\
    \tp(x)&=\prod_{j=1}^n\tp(x_j\given x_{C_j}).\notag
\end{align}
The first is the chain rule of Eq.~\eqref{eq:sampling-chain}, the second is the \textit{Markov approximation} of $p$, and the third is the sampled distribution of Eq.~\eqref{eq:sampling-output}. At step $j$, they draw the bit $x_j$ from its true distribution given all earlier bits, from its true distribution given the context, and from the sampled distribution given the context, respectively. Both results follow by passing from $p$ to $\tp$ through $\pM$.

The arguments hold for any distribution $p$ on $\{0,1\}^n$ and any contexts $C_j\subseteq[j-1]$. Sums over bitstrings run over those with $p(x)>0$, for which every conditional probability of $p$ below is positive. Where a context has probability zero, we let $p(\cdot\given x_{C_j})$ be uniform, a choice that never matters below.

\begin{proof}[Proof of Theorem~\ref{thm:sampling-reduced-states}, part (i)]
Taking the logarithm of the ratio of the first product in Eq.~\eqref{eq:pM} to the third, and multiplying and dividing each factor by that of the second, gives
\begin{equation}\label{eq:log_split}
    \begin{split}
    \log\frac{p(x)}{\tp(x)}={}&\sum_{j=1}^n\log\frac{p(x_j\given x_{<j})}{p(x_j\given x_{C_j})}\\
    &+\sum_{j=1}^n\log\frac{p(x_j\given x_{C_j})}{\tp(x_j\given x_{C_j})}.
    \end{split}
\end{equation}
We average both sides over $p$. The left-hand side becomes $\KL(p\|\tp)$ by Eq.~\eqref{eq:kl}. The $j$-th term of the first sum on the right-hand side becomes the CMI $I_j$ of Eq.~\eqref{eq:sampling-cmi}, which is Eq.~\eqref{eq:cmi} with the ratio in its logarithm written as $p(b\given y,z)/p(b\given z)$. The $j$-th term of the second sum depends only on the bits $x_{C_j}$ and $x_j$, which have the probability $p(x_{C_j})\,p(x_j\given x_{C_j})$, so that its average is $L_j$ of Eq.~\eqref{eq:sampling-conditional-error}. Together, the averages give $\KL(p\|\tp)=\sum_jI_j+\sum_jL_j$, which is Eq.~\eqref{eq:sampling-relative-entropy}. If the sampler gives probability zero to an outcome that $p$ allows, then $L_j$ and $\KL(p\|\tp)$ are both infinite.
\end{proof}

Equation~\eqref{eq:log_split} holds for any conditional probabilities in place of the sampler's. For $\pM$, its second sum vanishes, so that
\begin{equation}\label{eq:kl_markov}
    \KL(p\|\pM)=\sum_{j=1}^nI_j .
\end{equation}
The CMI error is thus the relative entropy between $p$ and its Markov approximation, and it vanishes if and only if $p=\pM$. Moreover, each $L_j$ averages relative entropies between two conditional distributions and is therefore nonnegative, so that $\KL(p\|\tp)\ge\sum_jI_j$ for every approximate state.

For part (ii) of Theorem~\ref{thm:sampling-reduced-states}, we bound the total variation distance by again passing from $p$ to $\tp$ through $\pM$, in three steps,
\begin{align}
    \TV(p,\tp)&\le\TV(p,\pM)+\sum_{j=1}^n\lambda_j,\label{eq:step_swap}\\
    \TV(p,\pM)&\le\sqrt{\tfrac12\sum_{j=1}^nI_j},\label{eq:step_context}\\
    \lambda_j&\le\sum_{x_{A_j}}\big|p(x_{A_j})-q(x_{A_j})\big|\notag\\
    &\le\big\|\rho_{A_j}-\trho_{A_j}\big\|_1.\label{eq:step_local}
\end{align}
Here $\lambda_j$ is the local error of qubit $j$,
\begin{equation}\label{eq:lambda}
    \lambda_j\coloneqq\sum_{x_{C_j}}p(x_{C_j})\,\TV\big(p(\cdot\given x_{C_j}),\tp(\cdot\given x_{C_j})\big),
\end{equation}
which is $L_j$ of Eq.~\eqref{eq:sampling-conditional-error} with the TVD in place of the KLD. Equation~\eqref{eq:step_swap} separates the CMI error, here $\TV(p,\pM)$, from the state error, and Eqs.~\eqref{eq:step_context} and~\eqref{eq:step_local} bound the two in turn. Inserting them into Eq.~\eqref{eq:step_swap} gives Eq.~\eqref{eq:sampling-local-state-bound}.

\begin{proof}[Proof of Theorem~\ref{thm:sampling-reduced-states}, part (ii)]
\emph{First step, Eq.~\eqref{eq:step_swap}.} The TVD between two probability distributions measures how little they overlap. Indeed, since $|p(x)-g(x)|=p(x)+g(x)-2\min\{p(x),g(x)\}$, any probability distribution $g$ satisfies
\begin{equation}\label{eq:overlap}
    \TV(p,g)=1-\sum_x\min\{p(x),g(x)\},
\end{equation}
where the sum is the overlap of $g$ with $p$. Applying it once with $g=\tp$ and once with $g=\pM$ turns Eq.~\eqref{eq:step_swap} into the equivalent statement that the overlap of $\tp$ with $p$ is at most $\sum_j\lambda_j$ smaller than that of $\pM$, which we now show.

By Eq.~\eqref{eq:pM}, the distributions $\tp$ and $\pM$ differ by one ratio for each qubit,
\begin{equation}\label{eq:ratios}
    \tp(x)=\pM(x)\prod_{j=1}^nw_j(x),\quad w_j(x)\coloneqq\frac{\tp(x_j\given x_{C_j})}{p(x_j\given x_{C_j})}.
\end{equation}
A ratio above one cannot lower the overlap at $x$, and a ratio below one lowers it at most in proportion. To make this precise, let $u_j\coloneqq[1-w_j]_+$, with $[u]_+\coloneqq\max\{u,0\}$, be the amount by which the ratio $w_j$ falls below one, and let $W\coloneqq\prod_j(1-u_j)\le1$. At every bitstring $x$,
\begin{align}
    \min\{p,\tp\}&\ge\min\{p,W\pM\}\ge W\min\{p,\pM\}\notag\\
    &\ge\Big(1-\sum_{j=1}^nu_j\Big)\min\{p,\pM\}\notag\\
    &\ge\min\{p,\pM\}-p\sum_{j=1}^nu_j.\label{eq:overlap_loss}
\end{align}
The first step uses $w_j\ge1-u_j$, so that $\tp\ge W\pM$, and the second $W\le1$. The third uses $\prod_j(1-u_j)\ge1-\sum_ju_j$ for numbers $u_j$ in $[0,1]$, and the fourth $\min\{p,\pM\}\le p$.

We now sum Eq.~\eqref{eq:overlap_loss} over $x$. By Eq.~\eqref{eq:overlap}, its left-hand side becomes $1-\TV(p,\tp)$, and the first term on its right-hand side becomes $1-\TV(p,\pM)$. The $j$-th term of the remaining sum becomes
\begin{align}
    \sum_x\,&p(x)\,u_j(x)\notag\\
    &=\sum_{x_{A_j}}p(x_{C_j})\big[p(x_j\given x_{C_j})-\tp(x_j\given x_{C_j})\big]_+\notag\\
    &=\lambda_j .\label{eq:swap_one}
\end{align}
The first equality holds because $u_j$ depends only on $x_{A_j}$ and $p(x_{A_j})=p(x_{C_j})\,p(x_j\given x_{C_j})$, and the second because the positive parts of the differences between two probability distributions sum to their TVD. The sum of Eq.~\eqref{eq:overlap_loss} over $x$ is thus $1-\TV(p,\tp)\ge1-\TV(p,\pM)-\sum_j\lambda_j$, which is Eq.~\eqref{eq:step_swap}. That is, each ratio $w_j$ of Eq.~\eqref{eq:ratios} costs at most the error of its conditional probability, weighted by the true probability of its context.

\emph{Second step, Eq.~\eqref{eq:step_context}.} By Eq.~\eqref{eq:kl_markov}, $\KL(p\|\pM)=\sum_jI_j$, and Pinsker's inequality, $\TV(p,\pM)\le\sqrt{\KL(p\|\pM)/2}$, then gives Eq.~\eqref{eq:step_context}.

\emph{Third step, Eq.~\eqref{eq:step_local}.} It remains to trace the error of a sampled conditional probability back to the quasi-marginals from which it is computed. Fix the outcomes $x_{C_j}$ of the context, and write $a_b\coloneqq p(x_{C_j},b)$ and $\tilde a_b\coloneqq|q(x_{C_j},b)|$ for the two values $b$ of the bit $x_j$. The true and the sampled conditional probabilities of $x_j=b$ are then $p(b\given x_{C_j})=a_b/(a_0+a_1)$ and $\tp(b\given x_{C_j})=\tilde a_b/(\tilde a_0+\tilde a_1)$, the latter by Eq.~\eqref{eq:conditional}. The TVD between two distributions of one bit is the absolute difference between their probabilities of the outcome $0$, so that, with $p(x_{C_j})=a_0+a_1$,
\begin{align}
    p(x_{C_j})\,&\TV\big(p(\cdot\given x_{C_j}),\tp(\cdot\given x_{C_j})\big)\notag\\
    &=(a_0+a_1)\,\bigg|\frac{a_0}{a_0+a_1}-\frac{\tilde a_0}{\tilde a_0+\tilde a_1}\bigg|\notag\\
    &=\frac{|a_0\tilde a_1-a_1\tilde a_0|}{\tilde a_0+\tilde a_1}\notag\\
    &=\frac{|\tilde a_1(a_0-\tilde a_0)-\tilde a_0(a_1-\tilde a_1)|}{\tilde a_0+\tilde a_1}\notag\\
    &\le\sum_b|a_b-\tilde a_b|\le\sum_{x_j}\big|p(x_{A_j})-q(x_{A_j})\big|.\label{eq:local_one}
\end{align}
The last equality adds and subtracts $\tilde a_0\tilde a_1$ in the numerator. The first inequality holds because $\tilde a_0$ and $\tilde a_1$ are at most $\tilde a_0+\tilde a_1$. For the second, recall that $a_b=p(x_{A_j})$ and $\tilde a_b=|q(x_{A_j})|$ with $x_j=b$, and that $\big|p(x_{A_j})-|q(x_{A_j})|\big|\le\big|p(x_{A_j})-q(x_{A_j})\big|$ because $p(x_{A_j})\ge0$. If both quasi-marginals vanish, Eq.~\eqref{eq:conditional} leaves the sampled conditional probabilities undefined, and Eq.~\eqref{eq:local_one} holds for any choice of them, since its left-hand side is at most $p(x_{C_j})$, which is then the value of its right-hand side.

Thus, summing both sides of Eq.~\eqref{eq:local_one} over $x_{C_j}$ gives the first inequality of Eq.~\eqref{eq:step_local}. For the second inequality, the numbers $p(x_{A_j})-q(x_{A_j})$ are the diagonal entries of $\rho_{A_j}-\trho_{A_j}$ in the computational basis, and the absolute values of the diagonal entries of a Hermitian operator sum to at most its trace norm, by Lemma~\ref{lem:diagonal}.
\end{proof}

The CMI error $\TV(p,\pM)$ also sets a lower bound on the error $\TV(p,\tp)$ of the sampler. To see this, we repeat the first step with the roles of $\tp$ and $\pM$ exchanged, so that the ratios $1/w_j$ take the place of the $w_j$. The bitstrings with $\tp(x)=0$, at which the ratios cannot be inverted, do not contribute to the overlap of $\tp$ with $p$ and can be left out. The sum that takes the place of Eq.~\eqref{eq:swap_one} is then $\sum_xp(x)\,[1-1/w_j(x)]_+$, which is again at most $\lambda_j$, since $p(x_j\given x_{C_j})\le\tp(x_j\given x_{C_j})$ wherever $w_j(x)>1$. The exchanged argument thus gives $\TV(p,\pM)\le\TV(p,\tp)+\sum_j\lambda_j$. Together with Eq.~\eqref{eq:step_swap},
\begin{equation}\label{eq:two_sided}
    \big|\TV(p,\tp)-\TV(p,\pM)\big|\le\sum_{j=1}^n\lambda_j .
\end{equation}
That is, the error of the sampler differs from the CMI error $\TV(p,\pM)$ by at most $\sum_j\lambda_j$, and accurate reduced states cannot remove the CMI error.

\section{Additional numerical experiments}\label{app:additional}

This appendix first studies how the choice of sampling order affects the samples, then compares the algorithm with exactly simulated states on lattices of $16$ and $25$ qubits, on chains of up to $1000$ qubits, and for thermal states.

\subsection{Choosing a sampling order}\label{subsec:order}

\begin{figure*}[t]
    \centering
    \includegraphics{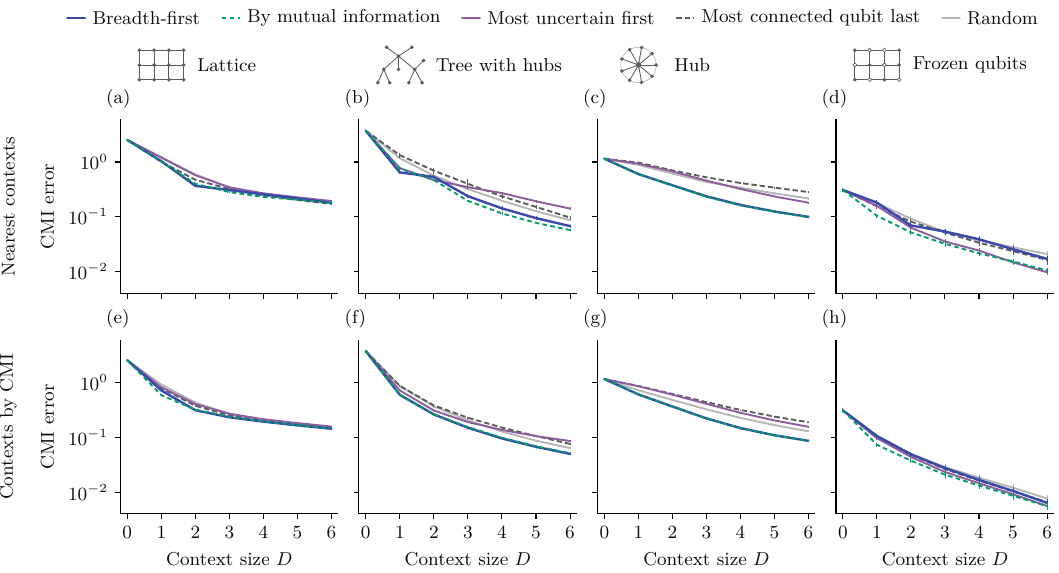}
    \caption{\textbf{Sampling orders on four kinds of systems.} CMI error $\sum_jI_j$ against the context size $D$ for five sampling orders, on states of $20$ qubits evolved from $|0\rangle^{\otimes20}$ under $H=\sum_{(i,j)}J_{ij}Z_iZ_j+\sum_ih_iX_i$ to $t=2$ with Trotter step $dt=0.1$ and measured in the computational basis. The columns differ in the coupling graph. (a, e) A $5\times4$ lattice with each $J_{ij}\in\{0.5,1\}$ chosen at random. (b, f) A random tree, grown by attaching each new qubit to an existing one with probability proportional to its number of neighbors, with $J_{ij}=1$. (c, g) A hub qubit coupled to all others with $J_{ij}\in[0.3,0.7]$, and a ring among the others with $J_{ij}\in[0.1,0.3]$. (d, h) The lattice of (a) with a random half of the qubits in a field $h_i=0.2$ (open circles in the sketch). All other fields are $h_i=1$. In the top row, each qubit is conditioned on up to $D$ of the earlier qubits closest to it on the graph, and in the bottom row on up to $D$ earlier qubits chosen one by one by their CMI with it. The orders are a breadth-first search from the qubit with the largest total coupling (indigo), the order by pairwise mutual information described in the text (green, dashed), the qubits from the most to the least uncertain (plum), the qubit with the largest total coupling drawn last and the others breadth-first (grey, dashed), and random orders (light grey). Each point is the mean over $20$ random instances, computed exactly from the state vector, with error bars of one standard error.}
    \label{fig:order}
\end{figure*}

The sampling order can be chosen freely, as noted in Section~\ref{subsec:representation}, but with short contexts this choice affects sample accuracy. Two bits that carry much information about each other should be drawn such that the earlier one enters the context of the later one. Otherwise, the sampler cannot use this information, which shows up as a large CMI $I_j$ in Eq.~\eqref{eq:sampling-cmi}. Accurate reduced states cannot compensate, since the CMI error $\sum_jI_j$ is a lower bound on the KLD (Theorem~\ref{thm:sampling-reduced-states}).

We compare three ways of choosing the order, which require increasing knowledge of the state. The first follows the circuit's connectivity graph alone. On a chain, this is the order of the sites, and on a lattice, one can snake through the rows, as in matrix product states for two-dimensional systems~\cite{stoudenmire2012studying}. Beyond this, we can use breadth-first search to extend this idea to any graph. We visit the neighbors of a site, then the neighbors of these that have not been visited yet, and so on. There still remain choices of which neighbors to visit first. One option is to go from most to least uncertain, that is, sorted by the entropy of their marginals $p(x_j)$, which we also use in the handwritten digit example in Appendix~\ref{app:mnist}. Another approach is via the mutual information between pairs of bits. It starts from the qubit with the largest total mutual information with the others and then repeatedly draws the qubit that has the largest mutual information with a qubit already drawn. This rule has a known justification. If every qubit is conditioned on a single earlier qubit, the one it shares the most information with, no other order gives a smaller CMI error~\cite{chow1968approximating}.

\begin{figure*}[t]
    \centering
    \includegraphics{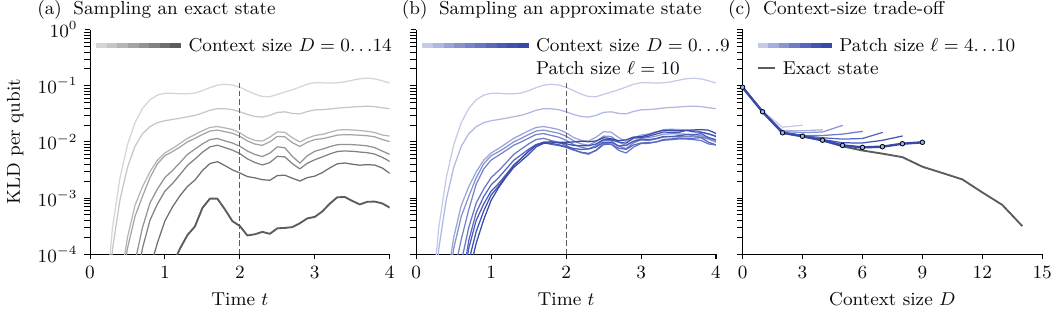}
    \caption{\textbf{The CMI and state errors, on a state simulated exactly.} KLD per qubit, $\KL(p\|\tp)/n$, between the Born distribution $p$ and the sampled distribution $\tp$, for the Trotterized evolution of $|0\rangle^{\otimes16}$ under the transverse-field Ising Hamiltonian $H=\sum_{\langle i,j\rangle}Z_iZ_j+\sum_iX_i$ on a $4\times4$ lattice with open boundaries, measured in the computational basis, with first-order Trotter steps of $dt=0.1$. All values are computed exactly, without sampling. (a) The algorithm reads the exact reduced states on the sets $A_j$, with contexts from $D=0$ (independent qubits) to $D=14$ qubits, from light to dark grey. The error is then the CMI error alone, $\sum_jI_j/n$, which vanishes at $D=15$. (b) The algorithm reads the patchwork representation with patches of $\ell=10$ qubits, with contexts from $D=0$ to $9$ qubits, from light to dark. Points at $t\le0.3$ with error below $10^{-6}$ per qubit are not shown because this representation is stored in single precision, which rounds small quasi-probabilities to zero. (c) At $t=2$, marked by the dashed lines in (a) and (b), the error against the context size for patches of $\ell=4$ to $10$ qubits and for the exact reduced states (grey). The gap between a curve and the grey one is the state error, $\sum_jL_j/n$ (Theorem~\ref{thm:sampling-reduced-states}).}
    \label{fig:exact_split}
\end{figure*}

We test these orders, together with random orders and an order that draws the qubit with the largest total coupling last, on states of $20$ qubits for which the CMI error can be computed exactly. We evolve $|0\rangle^{\otimes20}$ under $H=\sum_{(i,j)}J_{ij}Z_iZ_j+\sum_ih_iX_i$ with Trotter steps of $dt=0.1$ up to $t=2$ and measure in the computational basis. The couplings lie on four graphs, sketched in Fig.~\ref{fig:order}. The first is a $5\times4$ lattice with two coupling strengths. The second is a random tree in which a few qubits have many neighbors, and the third is a single hub qubit coupled to all others, which are weakly coupled along a ring. The fourth is the lattice again, with a random half of the qubits in a weak field $h_i=0.2$, where $h_i=1$ for all other qubits. These qubits stay close to their initial state, and we call them frozen. With the exact reduced states, the KLD is the CMI error alone (Theorem~\ref{thm:sampling-reduced-states}). Each qubit is conditioned on up to $D$ earlier qubits, either those closest to it on the graph, as in Section~\ref{subsec:representation}, or those chosen one by one by their CMI with it, as described in Appendix~\ref{app:mnist}.

On the lattice, the order matters little. All orders give nearly the same error once the contexts hold a few qubits [Fig.~\ref{fig:order}(a)], since every qubit then has nearby qubits drawn before it. The order matters when some qubits are more important than others. On the tree and with the hub, the breadth-first search and the order by mutual information, which both start from a well-connected qubit and move outward, give the smallest errors, and drawing the most connected qubit last is among the worst choices [Fig.~\ref{fig:order}(b,c)]. A qubit on which many others depend has to be drawn early to enter their contexts, whereas its own context cannot hold all of them if it is drawn late. With frozen qubits, the connectivity graph is a poor guide, and the breadth-first search does little better than random orders [Fig.~\ref{fig:order}(d)]. Drawing the uncertain qubits first works well here. With nearest contexts, it keeps frozen qubits out of others' contexts. The same order does poorly on the tree and with the hub. Only the mutual-information order is the best, or close to it, in all four cases.

Choosing the contexts by CMI lowers the error of every order in all four cases and brings the orders closer together [Fig.~\ref{fig:order}(e--h)]. A good choice of contexts thus partly makes up for a poor order, although a difference remains on the tree and with the hub. In practice, we must estimate the mutual information from the approximate state, and in our tests a rough estimate is enough. An order built from the one- and two-qubit expectation values of a patchwork representation with patches of only two qubits gives nearly the same CMI error as the order built from the exact state, since the order depends only on which pairs are more correlated than others. The order by mutual information is thus the most robust choice. The breadth-first search needs no knowledge of the state and works well when interactions are of similar strength and no qubit is nearly frozen.

\subsection{CMI and state errors on square lattices}\label{subsec:exact}

Theorem~\ref{thm:sampling-reduced-states} splits the relative entropy into a CMI error and a state error. To see the two separately, we consider a state small enough that its Born distribution $p$ can be computed exactly at every time step. We take the transverse-field Ising Hamiltonian $H=\sum_{\langle i,j\rangle}Z_iZ_j+\sum_iX_i$ on a $4\times4$ lattice and evolve $|0\rangle^{\otimes16}$ with first-order Trotter steps of $dt=0.1$ up to time $t=4$, measuring in the computational basis. Figure~\ref{fig:exact_split} shows the error along the whole evolution in panels (a) and (b), and at the intermediate time $t=2$ in panel (c). To approximate the state, we use patchwork representations with patches of $\ell=4$ to $10$ qubits, propagated as in Ref.~\cite{rudolph2026support}. The qubits are drawn one row after the other, each row from left to right, so that every qubit but the first has a neighbor drawn before it. Each qubit is conditioned on up to $D$ of the earlier qubits closest to it on the lattice, the one drawn first when two are equally close. We report the KLD per qubit, $\KL(p\|\tp)/n$, which is that of Theorem~\ref{thm:sampling-reduced-states} divided by the number of qubits and can thus be compared between systems of different sizes. Since the state is small, we compute it and its two parts, the CMI error $\sum_jI_j/n$ and the state error $\sum_jL_j/n$, exactly, without drawing samples, so the results carry no statistical noise.

We first let the algorithm read the exact reduced states on the sets $A_j$, so that the CMI error is the whole error [Fig.~\ref{fig:exact_split}(a)]. This error builds up during the first part of the evolution, as the qubits become correlated, and then stays at a similar level. At every time, it decreases as the contexts gain qubits. The first few qubits of a context remove most of the error of independent qubits, and further qubits lower it more slowly, until it vanishes for $D=15$, when each qubit is conditioned on all earlier ones, and the algorithm follows the chain rule exactly.

\begin{figure}[t]
    \centering
    \includegraphics{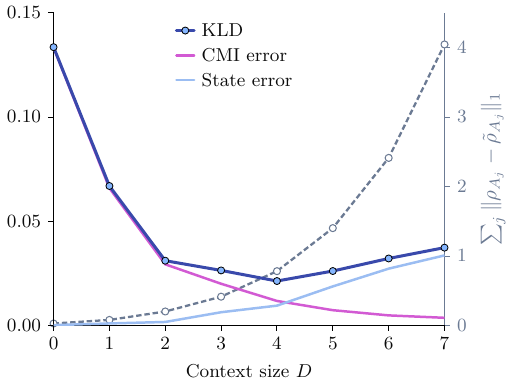}
    \caption{\textbf{CMI error and state error in sampling.} The KLD between the Born distribution $p$ and the sampled distribution $\tp$ splits according to Eq.~\eqref{eq:sampling-relative-entropy} into a CMI error $\sum_jI_j$ and a state error $\sum_jL_j$. A larger context size $D$ lowers the CMI error, since each bit is conditioned on more of the bits drawn before it, but raises the state error, since the approximate state must then be accurate on larger subsystems. The KLD is thus smallest at an intermediate context size. The reduced-state error $\sum_j\left\|\rho_{A_j}-\trho_{A_j}\right\|_1$ (dashed, right axis), which replaces the state error in the TVD bound of Eq.~\eqref{eq:sampling-local-state-bound}, follows the same trend. Shown is a $5\times5$ tilted-field Ising state at $t=2$ with patches of $\ell=8$ qubits, with all quantities computed exactly.}
    \label{fig:tradeoff}
\end{figure}

\begin{figure*}[t]
    \centering
    \includegraphics{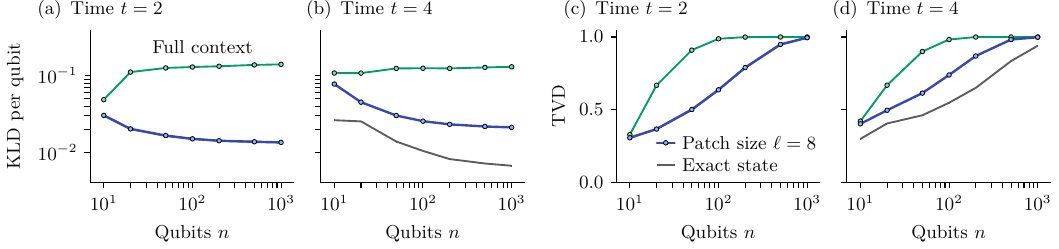}
    \caption{\textbf{Sampling chains of up to $1000$ qubits.} Error of the sampler against the number of qubits $n$, for the transverse-field Ising chain $H=\sum_iX_iX_{i+1}+\sum_iZ_i$ evolved from $|0\rangle^{\otimes n}$ with Trotter step $dt=0.1$ and measured in the computational basis at $t=2$ and $t=4$. (a, b) KLD per qubit, $\KL(p\|\tp)/n$, and (c, d) total variation distance, $\TV(p,\tp)$, between the Born distribution $p$ and the distribution $\tp$ of the sampler over bitstrings of $n$ qubits, estimated from $4000$ exact samples per point, with standard errors too small to be visible. The blue curves show the sampler on the representation with patch size $\ell=8$ and the context sizes given in the text, the grey curves the same sampler fed with the exact reduced states on the sets $A_j$, which coincide with the blue ones at $t=2$, and the green curves the full-context sampler of Appendix~\ref{app:global} on the same representation.}
    \label{fig:chain_size}
\end{figure*}

With a patchwork representation, the state error adds to the CMI error. For patches of $\ell=10$ qubits, the error is the same as with the exact reduced states at small contexts, but it then stops improving [Fig.~\ref{fig:exact_split}(b)], because the state error grows with $D$. Early in the evolution, when the representation is still accurate, the largest contexts remain the best, whereas later the error is smallest at an intermediate context size. The same trade-off appears for every patch size [Fig.~\ref{fig:exact_split}(c)]. Each curve follows the exact reduced states at small contexts and departs as $D$ approaches $\ell-1$; the best context holds about half as many qubits as a patch. Larger patches thus allow larger contexts and reach smaller errors. In practice, context size is limited by the growth of state error and by cost, which can grow as $2^D$ per qubit (Theorem~\ref{thm:cost}).

Figure~\ref{fig:tradeoff} shows the two errors as separate curves on a larger lattice, together with the reduced-state error of Theorem~\ref{thm:sampling-reduced-states}. We take the tilted-field Ising Hamiltonian $H=\sum_{\langle i,j\rangle}Z_iZ_j+h_x\sum_iX_i+h_z\sum_iZ_i$ with $h_x=0.9045$ and $h_z=0.809$ on a $5\times5$ lattice and evolve $|0\rangle^{\otimes25}$ up to $t=2$, with the same Trotter step, sampling order and contexts as above and patches of $\ell=8$ qubits. As the contexts grow, the CMI error falls, and the state error rises. The two are nearly equal at $D=4$, where the KLD is smallest, in line with the rule of thumb $D\approx\ell/2$ of Section~\ref{subsec:bound}. The reduced-state error $\sum_j\big\|\rho_{A_j}-\trho_{A_j}\big\|_1$ grows with $D$ as the state error does. Its values exceed one in the largest contexts because the trace norm also counts errors in the reduced states that do not affect measurements in the computational basis.

\subsection{Dependence on the number of qubits}

This subsection shows that the algorithm's error per qubit stays constant as the system grows, provided the contexts have fixed size, and that full contexts lose this property. Theorem~\ref{thm:sampling-reduced-states} writes the relative entropy as a sum over the qubits. With fixed-size contexts and correlations that decay with distance, a qubit far from the ends of a chain contributes the same amount to this sum, regardless of the chain length. The relative entropy thus grows in proportion to $n$, and the relative entropy per qubit approaches a constant. In the same limit, the total variation distance approaches one. Full contexts serve as the comparison. With them, the relative entropy can grow faster than $n$, so the relative entropy per qubit also keeps growing. At step $j$, the algorithm reads the quasi-marginal of the first $j$ qubits, which involves all the diagonal strings supported on them, whereas a patchwork representation stores only those inside a patch. As $ j$ grows, the missing strings become more numerous, so later qubits can be drawn less accurately than earlier ones, as in the example at the end of Appendix~\ref{app:global}. We test both statements on chains of up to $1000$ qubits.

To have exact probabilities at this size, we take the transverse-field Ising chain $H=\sum_{i=1}^{n-1}X_iX_{i+1}+\sum_{i=1}^nZ_i$ with open boundaries, from $n=10$ to $1000$ qubits, and evolve $|0\rangle^{\otimes n}$ with first-order Trotter steps of $dt=0.1$, measuring in the computational basis at $t=2$ and $t=4$. The circuit gates act on free fermions after a Jordan--Wigner transformation, so exact samples and their probabilities $p(x)$ can be computed in polynomial time~\cite{valiant2002quantum, terhal2002classical}. The circuit conserves the parity $\prod_iZ_i$, which a sampler with short contexts cannot enforce, so all the samplers below set the last bit to match the parity of the others.

We compare three variants of the algorithm, which all draw the qubits in the order of the chain. The first, as in the rest of this work, reads the patchwork representation with patches of $\ell=8$ consecutive qubits and conditions each qubit on the $D$ qubits before it, with $D=2$ or $3$ at $t=2$ and $D=3$ at $t=4$, chosen without reference to the exact state. The second variant uses the same contexts with the exact reduced states on the sets $A_j$, and thus has only the CMI error. The third uses full contexts on the same representation. For each sample $x$ drawn from $p$, every variant gives the probability $\tp(x)$ with which it produces $x$, so that $\KL(p\|\tp)$ and $\TV(p,\tp)$ are estimated as the averages of $\log[p(x)/\tp(x)]$ and of $\max\{0,1-\tp(x)/p(x)\}$ over $4000$ exact samples per point.

The KLD per qubit of the first variant behaves as expected [Fig.~\ref{fig:chain_size}(a,b)]. At both times, it decreases with $n$ at small sizes and levels off beyond about a hundred qubits. At $t=2$, it matches the second variant, fed with the exact reduced states, so the total error is the CMI error. At $t=4$, the state error dominates, and even independent qubits give a smaller error than the chosen contexts, since the exact state gains almost nothing from short contexts at this time while the state error grows with $D$. With full contexts, the error per qubit is several times larger at large sizes and still increases with $n$. In contrast, the total variation distance of every variant approaches one as $n$ grows [Fig.~\ref{fig:chain_size}(c,d)]. The KLD per qubit is thus the measure that stays informative at large sizes.

\subsection{Thermal states}

\begin{figure*}[t]
    \centering
    \includegraphics{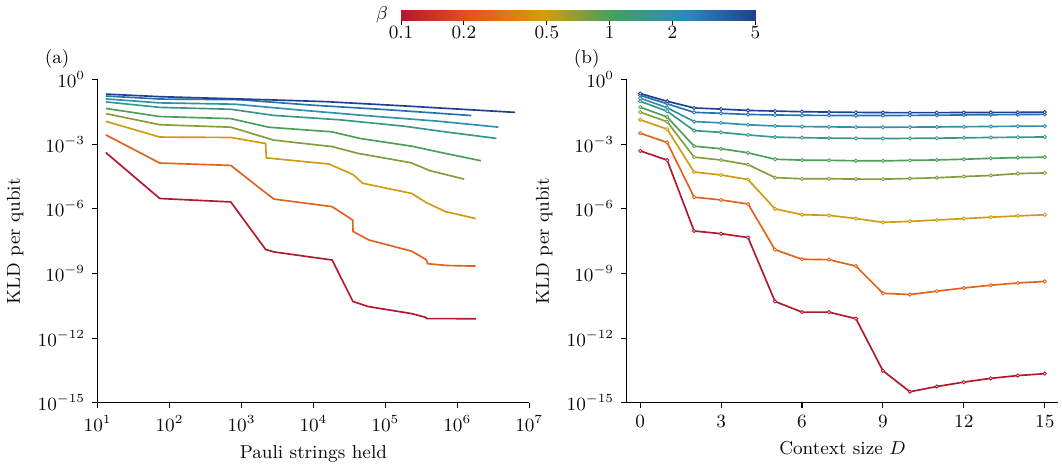}
    \caption{\textbf{Sampling thermal states.} Error of the sampler for thermal states of the Heisenberg model $H=\frac14\sum_{\langle i,j\rangle}(X_iX_j+Y_iY_j+Z_iZ_j)$ on the $4\times4$ lattice, prepared by imaginary-time evolution of truncated expansions with different truncation thresholds $\alpha$ and measured in the computational basis, at nine inverse temperatures from $\beta=0.1$ (red) to $\beta=5$ (dark blue). We compute the KLD per qubit, $\KL(p\|\tp)/n$, between the Born distribution $p$ of the exact thermal state and the sampler distribution $\tp$ exactly over all $2^{16}$ bitstrings. (a) Error against the number of Pauli strings held by the truncated expansion, with contexts of $D=8$ qubits. (b) Error against the context size $D$, for the largest expansion of each temperature.}
    \label{fig:thermal}
\end{figure*}

To complement the tests in Section~\ref{sec:numerics}, which use patchwork representations, we sample from thermal states represented as truncated expansions. Thermal states $\rho_\beta\coloneqq e^{-\beta H}/\Tr e^{-\beta H}$ at inverse temperature $\beta$ can be prepared by evolving the maximally mixed state $I/2^n$ in imaginary time, $\rho_\beta\propto e^{-\beta H/2}\,I\,e^{-\beta H/2}$~\cite{rudolph2026thermal}. A Trotter factor $e^{-\tau G/2}(\cdot)\,e^{-\tau G/2}$, with $G$ a Pauli string, leaves the strings that anticommute with $G$ unchanged and maps a string $P$ that commutes with $G$ to $\cosh(\tau)P-\sinh(\tau)PG$, after which the operator is divided by its trace. We represent the evolved operator as a truncated expansion (Section~\ref{subsec:states}), which drops, after each factor, strings whose coefficients are smaller than a threshold $\alpha$ in absolute value.

We take the Heisenberg model $H=\frac14\sum_{\langle i,j\rangle}(X_iX_j+Y_iY_j+Z_iZ_j)$ on the $4\times4$ lattice with open boundaries, at the nine inverse temperatures $\beta=0.1$, $0.25$, $0.5$, $0.75$, $1$, $1.5$, $2$, $3$ and $5$. Exact diagonalization of $H$ gives the Born distribution $p$ of the thermal state. The imaginary-time evolution uses second-order Trotter steps over four sets of disjoint bonds, with a step size small enough that the Trotter error lies well below every error shown in Fig.~\ref{fig:thermal}. The sampler draws the qubits and forms the contexts as in Appendix~\ref{subsec:exact}. Starting from $\alpha=2^{-2}$, we lower the threshold by factors of two until the expansion holds more than $10^6$ strings.

With contexts of $D=8$ qubits, the error decreases steadily as the expansion holds more strings, at every temperature, and more slowly the lower the temperature [Fig.~\ref{fig:thermal}(a)]. At high temperatures, about a million strings lower the error by many orders of magnitude, whereas at the lowest temperatures the same number of strings leaves a sizable error.

For the largest expansions, the error first drops quickly as the contexts gain qubits, is smallest at an intermediate context size, and then rises slowly up to the full contexts [Fig.~\ref{fig:thermal}(b)]. The full contexts are thus less accurate than the best ones, by a factor of several at high temperatures and only slightly at low temperatures. Since the CMI error can only decrease as the contexts gain qubits, this rise comes from the state error. Larger contexts involve longer diagonal strings, which typically have smaller coefficients and are the first to be dropped by the truncation.

\section{Details of the warm-started QAOA for Max-Cut}\label{app:qaoa_details}

This appendix gives the details behind Section~\ref{subsec:qaoa}. It summarizes the methods of Ref.~\cite{he2026rwsqaoa} that our simulation relies on, describes how we simulate and sample its circuits, and reports the results in detail.

\paragraph{Data and methods of Ref.~\cite{he2026rwsqaoa}.}
With one qubit per vertex of a graph $G=(V,E)$, the number of edges that a bitstring $x$ cuts is the eigenvalue of the cost operator $H_C\coloneqq\sum_{(i,j)\in E}\frac12(1-Z_iZ_j)$ on $|x\rangle$, and the cut fraction is this number divided by $|E|$. The warm start prepares qubit $i$ in the state $R_y(\theta_i)|0\rangle$, in which it is measured as 1 with probability $w_i\coloneqq\sin^2(\theta_i/2)$. Its angles maximize
\begin{equation}\label{eq:rws}
    \sum_{(i,j)\in E}(w_i+w_j-2w_iw_j)+4\lambda\sum_iw_i(1-w_i),
\end{equation}
the expected cut of the product state plus a term that favors probabilities away from 0 and 1, with $\lambda=0.6$ for 3-regular graphs. The state after $L$ layers, where $L$ is the depth, is
\begin{equation}\label{eq:rwsqaoa}
    |\psi_L\rangle\coloneqq\prod_{t=1}^Le^{-i\beta_tH_M(\theta)}e^{-i\gamma_tH_C/2}\bigotimes_iR_y(\theta_i)|0\rangle,
\end{equation}
with the mixing operator $H_M(\theta)\coloneqq\sum_i(\sin\theta_i\,X_i+\cos\theta_i\,Z_i)$ and the angles $\gamma_t$ and $\beta_t$ of Table~I of Ref.~\cite{he2026rwsqaoa}, which do not depend on the graph. In terms of the Hamiltonian $H$ of Eq.~\eqref{eq:maxcut}, $H_C=(|E|-H)/2$, so that the angles $\gamma_t$ used here correspond to $-\gamma_t/4$ in Eq.~\eqref{eq:qaoa}. The local search is one step of its Algorithm~3, that is, one pass over the vertices and one over the edges, which flips a vertex, or both vertices of an edge, whenever this strictly increases the cut. The reference values in Fig.~\ref{fig:qaoa}(c) match those in Fig.~3A, which averages over 6 graphs per size and labels the lower curve RWS, its name for the warm start alone. The dashed line in Fig.~\ref{fig:qaoa}(c) is the upper bound from Ref.~\cite{harangi2025rsb}, as quoted there. We refer to that work for the hardware experiments, the comparison with classical algorithms, and the runtime estimates.

\paragraph{Our simulation.}
We sample the depth-6 state on random 3-regular graphs of 21 sizes from 56 to $10^5$ qubits, including every size of the depth-6 curve of Fig.~3A of Ref.~\cite{he2026rwsqaoa}. We choose the number of graphs so that each size comprises about $2\times10^5$ qubits in total, from $3571$ graphs of $56$ qubits to two graphs of $10^5$ qubits. We generate each graph by pairing the three edge ends of every vertex at random, and reject graphs with self-loops, repeated edges, or several connected components. We label the vertices in breadth-first order, which is also the order in which the sampler draws the qubits. The warm start keeps the best of 100 runs of the Adam optimizer from random angles, each run to convergence, as in the code released by the authors~\cite{qokit}. Note, however, that their warm-starts appeared slightly under-converged, which is why our cuts tend to be higher. We then set the probabilities $w_i$ that lie within $10^{-3}$ of $0$ or $1$ exactly to these values, a step that the comparison with the exact distribution below relies on and that changes the cut fractions by less than $10^{-4}$. The representation holds all Pauli strings supported on connected sets of at most $\ell=5$ qubits of the graph, propagated with the closure of Ref.~\cite{rudolph2026support}, and the contexts contain up to $D=4$ qubits, chosen from the representation as described below. For each graph, we draw $2\times10^4$ samples of the depth-6 state and evaluate their cut fractions with and without local search. The cut fraction of the warm start is the exact expected value of its product state.

For a graph of $10^5$ qubits, the simulation of the circuit, the choice of the contexts, the samples, and their local search together take about $16$ minutes on $16$ CPU cores, with less than $20$\,GB of memory. This time does not include the warm-start optimization.

\paragraph{Comparison with the exact distribution.}
The inset of Fig.~\ref{fig:qaoa}(a) compares the sampled distribution $\tp$ with the Born distribution $p$ of the depth-6 state on two graphs of $1000$ qubits. Exact values at this size rest on the structure of the warm start. Maximizing Eq.~\eqref{eq:rws} drives about two thirds of the probabilities $w_i$ to within $10^{-3}$ of $0$ or $1$, and we set these exactly to $0$ or $1$. The Born distributions of the depth-6 state before and after this step differ by a TVD of at most $0.032$ and $0.020$ on the two graphs. Both the representation from which we sample and the exact distribution are computed for the state after it. For a qubit set in this way, the mixing operator acts as $\pm Z_i$. The qubit therefore remains in its basis state throughout the circuit, and its two-qubit gates act on the neighboring qubits as $Z$ rotations. The state is thus a product of basis states and of independent states on the connected clusters of the remaining qubits. We compute clusters of up to $26$ qubits as state vectors. The two graphs are among the first ten graphs of this size on which all larger clusters, of up to $91$ qubits, are trees. Since each two-qubit gate of the circuit is a sum of the identity and $Z_iZ_j$, the amplitudes of a tree cluster form a tree tensor network of bond dimension $2^6$, with one bit per layer on every edge. Contracting this network with its complex conjugate gives exact marginals, for which only the gates in the light cone of the queried qubits are needed. It also gives exact samples, drawn qubit by qubit along the tree together with their probabilities $p(x)$.

With these ingredients, the state error $\sum_jL_j$ of Eq.~\eqref{eq:sampling-conditional-error} follows exactly from the marginals of $p$ on the sets $A_j$. The CMI error $\sum_jI_j$ is the relative entropy between $p$ and its Markov approximation [Eq.~\eqref{eq:kl_markov}], which splits into a sum over the clusters. It is exact for the state-vector clusters. For the tree clusters, we compute exactly how much enlarging the contexts to eight qubits lowers it, which is a lower bound, and estimate the CMI error that remains with the enlarged contexts, a few percent of the total, from $2\times10^5$ exact samples of each cluster. Drawing from $p$ itself matters here, since a large share of the CMI error is carried by outcomes of small total probability, which estimators based on samples from $\tp$ underestimate. The KLD shown in the inset of Fig.~\ref{fig:qaoa}(a) is the sum of the two errors. As an independent check, we draw $2\times10^4$ exact samples of the whole graph, each cluster independently, and estimate the KLD and the TVD of entire bitstrings as the averages of $\log[p(x)/\tp(x)]$ and of $\max\{0,1-\tp(x)/p(x)\}$. This KLD estimate agrees with the sum of the two errors within the statistical errors, and the TVD at $D=4$ is about $0.05$. On the same two graphs, the average cut fraction of our samples agrees with the exact expected cut fraction to within $10^{-5}$.

In all panels of Fig.~\ref{fig:qaoa}, the representation holds patches of $\ell=5$ qubits; the qubits are drawn in breadth-first order, and the contexts are chosen from the representation alone. Starting from the empty set, each step adds the previously drawn qubit that most reduces the conditional entropy of $x_j$ given the context, evaluated from the normalized absolute values of the stored quasi-marginals as in Eq.~\eqref{eq:conditional}, provided the context and qubit $j$ remain within one patch. The steps end when no qubit lowers this entropy, or at four qubits. The points at $D<4$ in the inset of Fig.~\ref{fig:qaoa}(a) keep the first $D$ qubits of every context.

The main panel of Fig.~\ref{fig:qaoa}(a) shows the first of the two graphs. At each depth $L$ from 1 to 6, the circuit uses the angles of Table~I of Ref.~\cite{he2026rwsqaoa} for that depth. The circuits of different depths are thus separate circuits, and not the depth-6 circuit stopped after $L$ layers. For each depth, we draw $10^5$ exact samples of the whole graph as described above and $10^6$ samples with our algorithm, and compare the histograms of their cut fractions. The warm start ($L=0$) is a product state, from which our algorithm samples exactly. The TVD between the two histograms is at most $0.011$ at every depth.

Figure~\ref{fig:qaoa}(b) extends the independent check above to graphs of $56$ to $4000$ qubits and to depths 2, 4 and 6. Exact samples of a whole graph require that every cluster too large for a state vector is a tree. For each size, we therefore take the first graphs of our ensemble on which every cluster of more than $22$ qubits, the limit for state vectors in this test, is a tree, namely 40 graphs of $56$ and of $100$ qubits, 20 of $200$ and of $500$ qubits, 12 of $1000$ qubits, 8 of $2000$ qubits, and 4 of $3000$ and of $4000$ qubits. On each graph, we estimate the KLD of entire bitstrings as the average of $\log[p(x)/\tp(x)]$ over exact samples, from $3\times10^5$ samples at $56$ qubits to $2500$ at $4000$ qubits. Averaged over the sizes from $100$ qubits on, the KLD per qubit is $2.8\times10^{-4}$, $1.2\times10^{-4}$, and $0.9\times10^{-4}$ at depths 2, 4, and 6, respectively. The larger error at depth 2 comes from the larger angles $\gamma_t$ of that circuit and not from its depth, since the same two-layer circuit with the first two pairs of angles of the depth-6 circuit gives a KLD per qubit more than fifty times smaller.

\paragraph{Results.}
From $300$ to $10^4$ qubits, the average cut fraction of our samples at depth 6 lies within $0.003$ of the published values, and the expected cut fraction of our warm start agrees with them at a similar level. At $56$ qubits, our values lie above the published ones, by $0.013$ at depth 6 and by $0.015$ for the warm start. At $10^5$ qubits, a size not reported in Ref.~\cite{he2026rwsqaoa}, the average cut fraction at depth 6 is $0.91625\pm0.00002$ over the two graphs.

The standard deviation of the cut fraction for individual samples decreases steadily with the size, from about $5\times10^{-4}$ at $10^3$ qubits to $6\times10^{-5}$ at $10^5$ qubits in the median across the graphs. The local search raises the average cut fraction at depth 6 only slightly, and by a similar amount at every size.

\section{Details of the one-layer QAOA for near-symmetric Max-SAT}\label{app:maxsat_details}

This appendix gives the details behind Section~\ref{subsec:maxsat}. It describes the problems, the circuit's action, and our simulations, and it proves that sampling from single-qubit patches returns the planted bitstring with a probability that stays above a constant as the number of qubits grows.

\paragraph{Construction of the problems.}
The problems are maximum satisfiability (Max-SAT) formulas built around a planted bitstring $s\in\{0,1\}^n$, which is the optimum to be found. A clause is an OR of at most $k$ of the bits $y_i=x_i\oplus s_i$ or their negations, and the cost of a bitstring $x$ is the number of clauses that it violates. A formula is specified by a few clause types, each fixing the number of bits and how many of them are negated, and it contains the clauses of these types on all choices of bits. The cost Hamiltonian is thus a sum of $\Theta(n^k)$ projectors,
\begin{equation}\label{eq:maxsat}
    H=\sum_{\alpha}\Pi_\alpha,
\end{equation}
where $\Pi_\alpha$ projects onto the one assignment of the bits of clause $\alpha$ that violates it, and is a sum of Pauli-$Z$ strings on these bits. Since all bits are treated alike, the cost of $x$ depends only on its Hamming distance $h$ to $s$, through a polynomial $c(h)$ of degree $k$.

Two further steps make the problems harder for classical solvers. First, the bits are split into two halves of $n/2$ bits each that enter the formula symmetrically, and a clause type may take a prescribed number of bits from each half. The cost then depends on the Hamming distances of both halves to $s$, and its landscape has additional sub-optimal minima. Second, each clause is kept only with probability $f$, which breaks the permutation symmetry of the bits and leaves a \textit{near-symmetric} formula.

\paragraph{The two problem families.}
The 5-SAT and 6-SAT families are those of Fig.~4 of Ref.~\cite{montanaro2024quantum}, which we state here in full. We write $(m,r)$ for a clause that acts on $m$ bits of the same half, $r$ of which are negated, and $(m,r)+(m',r')$ for a clause that acts on $m$ bits of one half, $r$ of them negated, and on $m'$ bits of the other half, $r'$ of them negated. A clause is violated when its negated bits differ from $s$ and its other bits agree with $s$. The 5-SAT family contains the clauses $(5,1)$, $(4,4)$, and $(3,0)$ on each half, and the clauses $(3,1)+(2,0)$ across the two halves. The 6-SAT family contains the clauses $(6,1)$, $(5,5)$, $(5,1)$, $(4,0)$, and $(4,1)$ on each half, and the clauses $(3,1)+(3,0)$ and $(3,3)+(3,3)$ across the two halves. Each formula contains these clauses on all choices of bits. As in Ref.~\cite{montanaro2024quantum}, a clause $(m,r)$ with $0<r<m$ is counted $r!\,(m-r)!$ times, and a clause $(m,r)+(m',r')$ as often as the product of the counts of its two parts. We call this full list of clauses the \textit{symmetric formula} of the family, and a random selection of its clauses an \textit{instance}.

The reference does not provide its instances. We generate ours by drawing $s$ uniformly at random and keeping every clause, including each repetition, independently with probability $f=0.8$. The circuit has the angles $\beta=\pi/4$ and $\gamma=\Gamma\pi/(fn^{k-1})$, with $\Gamma=256/9$ for the 5-SAT family and $\Gamma=6144/55$ for the 6-SAT family. These are the angles of Theorem~3.7 of Ref.~\cite{montanaro2024quantum}, divided by $f$ as in its Theorem~4.1.

\paragraph{Action of the circuit.}
The circuit is a single QAOA layer, that is, Eq.~\eqref{eq:qaoa} with $L=1$, $H_M=\sum_iX_i$, and $|\psi_0\rangle=|+\rangle^{\otimes n}$. To understand what it does on these formulas, we expand the cost around the typical bitstrings. Almost all bitstrings in the initial superposition lie at distances $h=n/2\pm O(\sqrt{n})$ from $s$, where the cost is linear in $h$ to leading order. A cost that is linear in the Hamming distance is a sum of single-qubit terms,
\begin{equation}\label{eq:maxsat_field}
    H\approx-\frac{c'(n/2)}{2}\sum_{i}(-1)^{s_i}Z_i+\mathrm{const},
\end{equation}
where $c'(n/2)$ is the slope of the cost at the typical distance, which is the same for both halves. For $\gamma=-\pi/[2c'(n/2)]\propto n^{-(k-1)}$, the cost layer rotates each qubit by $\pi/2$ about the $Z$ axis, from $|+\rangle$ to one of the two eigenstates of $Y$ depending on $s_i$. The mixer with angle $\beta=\pi/4$ rotates by $\pi/2$ about the $X$ axis and takes these eigenstates to $|s_i\rangle$. To leading order, the circuit thus prepares the product state $|s\rangle$. The curvature of the cost adds an interaction of strength $O(1/n)$ between every pair of qubits, which lowers the probability of $s$ from one to a constant~\cite{montanaro2024quantum}.

\paragraph{Simulations.}
We simulate sizes from $n=28$. The cost layer is applied as one rotation per Pauli-$Z$ string of $H$, and each bit is drawn conditioned on the $\ell-1$ bits before it. The planted bitstring $s$ is the bitstring of lowest cost of the symmetric formulas from $n=24$ on for the 5-SAT family and from $n=26$ on for the 6-SAT family, and thus at every size that we simulate. Each point in Fig.~\ref{fig:maxsat} is an average over three instances where a simulation takes less than about an hour, and a single instance otherwise. The probability $p\coloneqq\tilde p(s)$ that a sample is $s$ differs by less than $1\%$ between the instances of a size.

We compute $p$ exactly, as the product of the conditional probabilities with which Algorithm~\ref{algo:sampling} returns $s$ (see the end of Appendix~\ref{app:cost}), so that it carries no statistical error. The time to solution adds the time to propagate the circuit, the time to set up the sampler, and $1/p$ times the time to draw one sample and evaluate its cost, all measured on one CPU core. Evaluating the cost of a sample takes one pass over the $\Theta(n^k)$ clauses, which scales as the simulation at $\ell=1$ does.

The solver times quoted in Section~\ref{subsec:maxsat} are the median runtimes of akmaxsat, the fastest of the three exact solvers in Fig.~4 of Ref.~\cite{montanaro2024quantum}, read off that figure.

\paragraph{Closed form for single-qubit patches.}
For $\ell=1$, the simulation can be followed by hand. We write $H=\sum_T w_T Z_T$, where $Z_T$ is the Pauli-$Z$ string on the set of qubits $T$. The single-qubit string $Z_i$ rotates the Bloch vector of qubit $i$ about the $Z$ axis, as described above. Any longer string containing qubit $i$ moves part of its reduced state onto strings on several qubits, which single-qubit patches do not store, and therefore only shortens the Bloch vector by a factor of $\cos(2\gamma w_T)$. After the mixer, we obtain
\begin{equation}\label{eq:maxsat_single}
    \langle Z_i\rangle=\sin(2\gamma w_{\{i\}})\prod_{T\ni i,\,|T|\geq2}\cos(2\gamma w_T).
\end{equation}
The simulation thus passes once over the $\Theta(n^k)$ Pauli strings of $H$, as many operations as a single QAOA shot has gates.

\paragraph{Guarantee for single-qubit patches.}
For $\ell=1$, the bits are drawn independently, and Eq.~\eqref{eq:maxsat_single} gives the probability that bit $i$ is drawn equal to its planted value $s_i$,
\begin{equation}\label{eq:maxsat_bit}
    q_i\coloneqq\frac12\Big[1+\sigma_i\sin\theta_{\{i\}}\prod_{T\ni i,\,|T|\geq2}\cos\theta_T\Big],
\end{equation}
where $\sigma_i\coloneqq(-1)^{s_i}$ and $\theta_T\coloneqq2\gamma w_T$ is the angle of the rotation generated by the string $Z_T$. A sample is $s$ with probability $p=\prod_iq_i$. Since the angles of the strings on two qubits are of order $1/n$, each bit is wrong with a probability of order $1/n$, and $p$ then stays above a constant for large $n$, as for the exact QAOA. The following proposition proves this for all instances except a fraction exponentially small in $n$, and we derive the limit of $p$ after the proof.

\begin{proposition}[Single-qubit patches return the planted bitstring]\label{prop:maxsat}
Consider the 5-SAT or the 6-SAT family, with each clause kept independently with probability $f$, and its one-layer QAOA circuit at the angles of Ref.~\cite{montanaro2024quantum}, simulated on single-qubit patches. There are constants $C$ and $c>0$, independent of $n$ and of $s$, such that an instance drawn at random satisfies the following with probability at least $1-2n\,e^{-cn^{k-2}}$. Every bit is drawn correctly with probability $q_i\geq1-C/n$, and therefore
\begin{equation}\label{eq:maxsat_guarantee}
    p\geq\Big(1-\frac{C}{n}\Big)^{n}\geq e^{-2C}\qquad\text{for }n\geq2C.
\end{equation}
\end{proposition}

The proof bounds the two factors in the bracket of Eq.~\eqref{eq:maxsat_bit}, namely $\sigma_i\sin\theta_{\{i\}}$ and the product of cosines. The rotation of each qubit by its own string is close to a quarter turn (Steps~1 and~2), and all longer strings together shorten its Bloch vector only slightly (Step~3). Quantities with a bar refer to the symmetric formula.

\begin{proof}
\emph{Step 1. In the symmetric formula, each qubit is rotated by nearly a quarter turn.} We first express the coefficient $w_{\{i\}}$ of the single-qubit string $Z_i$ through the cost. This coefficient measures how the cost depends on bit $i$ alone. It is half the difference between the cost averaged over all bitstrings with $x_i=0$ and the cost averaged over all bitstrings with $x_i=1$, because every other term of $H=\sum_Tw_TZ_T$ averages to zero or is the same in both cases. For the symmetric formula, the cost depends on bit $i$ only through whether it agrees with its planted value $s_i$, so that
\begin{equation}\label{eq:maxsat_field_exact}
    \bar w_{\{i\}}=-\frac{\sigma_i}{2}\,\Delta,
\end{equation}
where $\Delta$ is the average increase in cost when one bit is changed from its planted value to the opposite, with the other $n-1$ bits random. The sign $\sigma_i$ accounts for whether the planted value is $0$ or $1$. The increase $\Delta$ is the same for every bit, since the bits of a half are treated alike and the two halves enter the formula symmetrically.

We next relate $\Delta$ to the slope of the cost. In a random bitstring, about half of the bits of each half differ from $s$. Hence $\Delta$ is the increase of the cost per additional wrong bit around this typical point, which is the slope $c'(n/2)$ of Eq.~\eqref{eq:maxsat_field}. The number of wrong bits fluctuates around its typical value by a relative amount of order $1/\sqrt{n}$. Since the cost is a polynomial, its slope varies smoothly, and fluctuations above and below the typical value shift it in opposite directions. These shifts cancel on average, so that $\Delta$ differs from the slope only by a relative amount of order $1/n$. Replacing $\Delta$ by the slope in Eq.~\eqref{eq:maxsat_field_exact} gives Eq.~\eqref{eq:maxsat_field}.

Finally, the angle of the reference for the symmetric formula, $\bar\gamma=\Gamma\pi/n^{k-1}$, is fixed by the slope of the cost. It equals $-\pi/[2c'(n/2)]$ up to a relative correction of the same order. Inserting it and Eq.~\eqref{eq:maxsat_field_exact} into $\bar\theta_{\{i\}}=2\bar\gamma\,\bar w_{\{i\}}$ gives
\begin{equation}\label{eq:maxsat_quarter}
    \bar\theta_{\{i\}}=\sigma_i\frac{\pi}{2}+O\Big(\frac1n\Big).
\end{equation}
Equation~\eqref{eq:maxsat_quarter} and the argument leading to it follow Ref.~\cite{finvzgar2026fault}, which uses the signs of the coefficients $w_{\{i\}}$ to read $s$ directly from the list of clauses.

\emph{Step 2. Keeping the clauses at random changes this rotation only slightly.} We show that, on nearly every instance, the angle $\theta_{\{i\}}$ of every bit lies within $n^{-1/2}$ of the angle $\bar\theta_{\{i\}}$ of the symmetric formula.

We first write $\theta_{\{i\}}$ as a sum of independent terms. For an instance, the coefficient $w_{\{i\}}$ is a sum over the clauses of the symmetric formula that contain bit $i$. A clause adds a fixed amount of magnitude at most one if it is kept, and nothing otherwise. The angle $\theta_{\{i\}}=2\gamma w_{\{i\}}$ is thus a sum of independent terms, one per clause. Its mean is $\bar\theta_{\{i\}}$, because a clause is kept with probability $f$ while the instance is simulated at the angle $\gamma=\bar\gamma/f$, and the two factors cancel. A clause has at most $k$ bits, so at most $An^{k-1}$ clauses contain bit $i$, where $A$ is a constant that depends only on the family and not on $n$. Each of them changes $\theta_{\{i\}}$ by at most $2|\gamma|$, which is of order $n^{1-k}$ for the angles given above.

We next bound the deviation of this sum from its mean. Hoeffding's inequality~\cite{hoeffding1963probability} states that a sum of $N$ independent terms, each varying by at most $d$, deviates from its mean by at least $\tau$ with probability at most $2\exp[-2\tau^2/(Nd^2)]$. With $N\leq An^{k-1}$, $d\leq2|\gamma|$, and $\tau=n^{-1/2}$, it gives
\begin{equation}\label{eq:maxsat_hoeffding}
    \Pr\!\Big[\big|\theta_{\{i\}}-\bar\theta_{\{i\}}\big|\geq n^{-1/2}\Big]\leq2\exp\!\Big(-\frac{1}{2A\gamma^2n^{k}}\Big)\leq2e^{-cn^{k-2}}
\end{equation}
for a constant $c>0$, where the last step uses that $\gamma$ is of order $n^{1-k}$. By the union bound, $|\theta_{\{i\}}-\bar\theta_{\{i\}}|<n^{-1/2}$ holds for all $n$ bits at once with probability at least $1-2n\,e^{-cn^{k-2}}$.

Finally, we turn this bound on the angle into a bound on the first factor of Eq.~\eqref{eq:maxsat_bit}. On such an instance, adding the distance $O(1/n)$ of Eq.~\eqref{eq:maxsat_quarter} gives $|\theta_{\{i\}}-\sigma_i\pi/2|<n^{-1/2}+O(1/n)\leq2n^{-1/2}$ for large $n$. Let $t\coloneqq\theta_{\{i\}}-\sigma_i\pi/2$ be the distance of the angle from the quarter turn $\sigma_i\pi/2$. Then $\sigma_i\sin\theta_{\{i\}}=\cos t$, so that this factor equals one at the quarter turn and decreases only with the square of the distance from it. With $\cos t\geq1-t^2/2$ and $|t|\leq2n^{-1/2}$, we obtain
\begin{equation}\label{eq:maxsat_own}
    \sigma_i\sin\theta_{\{i\}}\geq1-\frac2n.
\end{equation}

\emph{Step 3. The longer strings shorten the Bloch vector only slightly.} We show that the product of cosines in Eq.~\eqref{eq:maxsat_bit} is close to one. This holds for every instance.

We first bound the angle of a single string. Let $T$ be a set of $r\geq2$ bits. A clause that contains all of them has at most $k-r$ further bits, so at most $An^{k-r}$ clauses contain $T$. Each adds at most one in magnitude to the coefficient $w_T$, whether or not other clauses are kept, so that $|w_T|\leq An^{k-r}$. Since $\gamma$ is of order $n^{1-k}$, the angle $\theta_T=2\gamma w_T$ satisfies $|\theta_T|\leq Bn^{1-r}$ for a constant $B$. Strings on two qubits, $r=2$, thus have angles of order $1/n$, and longer strings have smaller ones.

Next, we add up the strings that contain bit $i$. At most $n^{r-1}$ sets of $r$ bits contain it, each with $\theta_T^2\leq B^2n^{2-2r}$, so that
\begin{equation}\label{eq:maxsat_squares}
    \sum_{T\ni i,\,|T|\geq2}\theta_T^2\leq\sum_{r=2}^{k}n^{r-1}B^2n^{2-2r}=B^2\sum_{r=2}^{k}n^{1-r}\leq\frac{kB^2}{n}.
\end{equation}
In the last step, the sum has fewer than $k$ terms, and none of them exceeds $1/n$.

Finally, we turn this sum into a bound on the product. For large $n$, all these angles have magnitude less than $\pi/2$, since each is at most $B/n$. Their cosines thus lie between $0$ and $1$. A product of such numbers is at least one minus the sum of their distances from one, $\prod_ju_j\geq1-\sum_j(1-u_j)$, and each distance is small, $1-\cos t\leq t^2/2$. Together with Eq.~\eqref{eq:maxsat_squares}, this gives
\begin{equation}\label{eq:maxsat_longer}
    \prod_{T\ni i,\,|T|\geq2}\cos\theta_T\geq1-\frac{kB^2}{2n}.
\end{equation}

\emph{Conclusion.} Inserting Eqs.~\eqref{eq:maxsat_own} and~\eqref{eq:maxsat_longer} into Eq.~\eqref{eq:maxsat_bit}, and using $(1-a)(1-b)\geq1-a-b$, gives $q_i\geq1-C/n$ with $C\coloneqq1+kB^2/4$. This holds for $n$ above a constant $n_0$. For smaller $n$ it holds trivially once $C$ is increased to at least $n_0$, since then $1-C/n\leq0$. Since the bits are drawn independently, $p=\prod_iq_i\geq(1-C/n)^n$, which is the first inequality in Eq.~\eqref{eq:maxsat_guarantee}. The second follows from $1-x\geq e^{-2x}$ for $0\leq x\leq1/2$.
\end{proof}

Proposition~\ref{prop:maxsat} guarantees that $p$ stays above a constant for large $n$, but it does not specify that constant. We obtain it for symmetric formulas, on which every bit has the same probability $q_i$. The probabilities on our near-symmetric instances agree with Eq.~\eqref{eq:maxsat_single} evaluated on the symmetric formula at every size [dotted lines in Fig.~\ref{fig:maxsat}(c,d)].

We first find the probability of a wrong bit. On the symmetric formulas, the rotation of a qubit by its own string is within $O(1/n)$ of a quarter turn [Eq.~\eqref{eq:maxsat_quarter}], so that the first factor of Eq.~\eqref{eq:maxsat_bit} differs from one only at order $n^{-2}$. The probability of a wrong bit thus comes from the product of cosines. Since $\cos t\approx1-t^2/2$ for small angles, Eq.~\eqref{eq:maxsat_bit} gives
\begin{equation}\label{eq:maxsat_wrong}
    1-q_i=\frac14\sum_{T\ni i,\,|T|\geq2}\bar\theta_T^2+O(n^{-2}).
\end{equation}
By the counting of Step~3, the strings on more than two qubits contribute to this sum only at order $n^{-2}$. The probability of a wrong bit is therefore set by the strings on two qubits, which correspond to interactions between pairs of qubits described above.

We next combine the $n$ bits. Keeping only the strings on two qubits in Eq.~\eqref{eq:maxsat_wrong}, each bit is wrong with probability $\frac14\sum_{j\neq i}\bar\theta_{\{i,j\}}^2$ to leading order. Each of these $n-1$ angles is of order $1/n$, so that this probability is $C_\infty/n$ with $C_\infty\coloneqq\lim_{n\to\infty}\frac{n}{4}\sum_{j\neq i}\bar\theta_{\{i,j\}}^2$. Hence $p=\prod_iq_i$ approaches $e^{-C_\infty}$.

Evaluating this limit, we find $e^{-C_\infty}\approx0.296$ for the 5-SAT family and $9.3\times10^{-4}$ for the 6-SAT family, against $0.652$ and $0.226$ for the exact QAOA~\cite{montanaro2024quantum}. These are the dashed lines in Fig.~\ref{fig:maxsat}(c,d), and their ratios are the factors of about $2$ and $240$ quoted in Section~\ref{subsec:maxsat}.

\section{Details of the sample-based Krylov quantum diagonalization}\label{app:skqd_details}

\begin{table*}[t]
\captionsetup{format=plain, font=small, justification=Justified, singlelinecheck=false}
\caption{Exact check on single blocks of the Hamiltonian of Ref.~\cite{kirby2026skqd}, for Trotter circuits with the terms in the order of the Hamiltonian file. We sample with $\ell=6$ and $D=5$. For each model, the probability of the eight support bitstrings of the block after $k=10$ time steps, in the exact distribution and in ours, the total variation distance (TVD) between the two distributions at that step, and the total number of shots that exact samples, our samples, independent qubits from the same representations ($D=0$) and independent qubits from single-qubit patches ($\ell=1$) need for a $95\%$ chance of having sampled all eight support bitstrings by $d=10$.}
\label{tab:skqd_blocks}
\begin{tabular}{lcccccccc}
\toprule
 & & \multicolumn{2}{c}{\makecell[b]{Support\\probability}} & & \multicolumn{4}{c}{Shots needed} \\
\cmidrule(lr){3-4} \cmidrule(lr){6-9}
Model & Qubits & Exact & Ours & TVD & Exact & Ours & $D=0$ & $\ell=1$ \\
\midrule
Block 1 & 16 & 0.96 & 0.45 & 0.54 & 373 & 1063 & 1033 & 7501 \\
Block 2 & 16 & 0.88 & 0.44 & 0.52 & 418 & 2684 & 1202 & 7732 \\
Block 3 & 16 & 0.84 & 0.41 & 0.53 & 446 & 1499 & 1142 & 7754 \\
Block 1 with its couplings & 19 & 0.95 & 0.43 & 0.54 & 378 & 1067 & 777 & 10270 \\
Block 2 with its couplings & 20 & 0.78 & 0.36 & 0.56 & 459 & 2967 & 1502 & 10199 \\
Block 3 with its couplings & 19 & 0.72 & 0.36 & 0.52 & 523 & 2143 & 1588 & 9025 \\
\bottomrule
\end{tabular}
\end{table*}

This appendix provides details for Section~\ref{subsec:skqd}. It summarizes the data and methods of Ref.~\cite{kirby2026skqd} that our simulation relies on, describes how we simulate and sample its circuits, and reports two further tests on the Trotter step and the order of the Hamiltonian terms.

\paragraph{Data and methods of Ref.~\cite{kirby2026skqd}.}
The Hamiltonian $H=\sum_kh_kP_k$ and the initial bitstring $x_0$ are posted on the quantum-advantage tracker~\cite{qatracker49q}. The ground-state energy, $E_0=-85.58662506986455$, and the $60$ circuits that the device ran, as OpenQASM files, are posted with the submission of the experiment~\cite{qatracker49qskqd}. The ground state is supported on $512$ bitstrings: eight on each of the three blocks of $16$ qubits. Circuit $(k_{\mathrm{AQC}},k_Q)$, with $k_{\mathrm{AQC}}\in\{1,\dots,20\}$ and $k_Q\in\{0,1,2\}$, approximates the Krylov state $|\psi_k\rangle\coloneqq e^{-ik\Delta tH}|x_0\rangle$ with $k=k_{\mathrm{AQC}}+k_Q$ and time step $\Delta t=0.2563$, by a compressed circuit for the first $k_{\mathrm{AQC}}$ time steps~\cite{robertson2025aqc} followed by $k_Q$ Trotter steps compiled with Rustiq~\cite{martiel2025rustiq, debrugiere2024faster}. At Krylov dimension $d$, the pool is the set of bitstrings in whose span $H$ is diagonalized, and it contains $x_0$ and every bitstring measured by circuits with $k_{\mathrm{AQC}}\le d-1$. Bitstrings that $H$ connects to no other bitstring of the pool are removed, and $H$ projected onto the remaining ones is diagonalized with the Lanczos method. The energies obtained on the quantum device are taken from~\cite[Fig. 3]{kirby2026skqd}, the number of shots of each circuit from its Fig.~15, and the number of support bitstrings still missing after each circuit, on the device and in its tensor-network simulation, from its Fig.~11. We refer to that work for all further details.

\paragraph{Our simulation.}
We convert the gates of each circuit into single-qubit Pauli rotations and CNOT gates, and write each CNOT gate as three Pauli rotations. We rewrite each appended Trotter step by moving all its Clifford gates to the end, turning it into rotations about Pauli strings on one to five neighboring qubits, followed by a Clifford circuit that acts on at most three qubits at a time. Patchwork Pauli propagation follows each circuit gate by gate, with the closure of Ref.~\cite{rudolph2026support}. Its patches are connected sets of at most $\ell=7$ qubits in the graph that joins every pair of qubits on which a term of $H$ or a two-qubit gate in the circuit acts ($132$ edges, three more than the interaction graph of $H$). The sampler draws the qubits in the order of their labels and conditions each qubit on up to $D=6$ of the nearest earlier qubits that lie with it inside a patch. For every circuit, we draw as many samples as the experiment took shots, and we form the pools and diagonalize as described above. We repeat the sampling and the diagonalization eleven times with independent random numbers and show the median energy. Our algorithm follows all $60$ circuits in $45$ minutes on $16$ CPU cores, with $7.2$\,GB of memory. Each run then draws all $1.21\times10^8$ samples in $12$ seconds on eight cores and reaches its first exact energy after about half an hour, almost all of it spent in the Lanczos method.

\paragraph{Results.}
In nine of the eleven runs, the pools contain all $512$ support bitstrings from $d=14$ on, in one run from $d=13$ and in one from $d=15$, and the energy becomes exact at that point in every run. With contexts of $D=\ell-1$ qubits and eleven runs each, patches of $\ell=4$, $5$ and $6$ qubits also give the exact energy at a median of $d=14$. Patches of $\ell=3$ qubits give it at a median of $d=11$, since their less accurate states spread the samples over more distinct bitstrings, and single-qubit patches find no support bitstring other than $x_0$ up to $d=21$. Without the rewriting of the appended Trotter steps, the same circuits give the exact energy at Krylov dimensions close to that of the device.

\paragraph{Trotter step.}
For Fig.~\ref{fig:skqd}(b), we prepare the $22$ Krylov states $|\psi_k\rangle$ of the experiment, $k=1,\dots,22$, which are those that its circuits approximate up to its largest Krylov dimension $d=21$, with uncompressed circuits that we build ourselves. For a Trotter step $\delta$, the state $|\psi_k\rangle$ is prepared by $n_k=\lceil k\Delta t/\delta\rceil$ first-order Trotter steps of equal size $k\Delta t/n_k$, which apply the terms of $H$ in the order of the Hamiltonian file~\cite{qatracker49q}. All steps $\delta$ thus target the same states. The patches have $\ell=4$ to $7$ qubits on the graph described above, and the contexts $D=\ell-1$ qubits.

The energy is exact once the pool contains all $512$ support bitstrings. The number of samples required follows from the probabilities $q_k(x)$ with which our sampler produces each support bitstring $x$ from the representation of $|\psi_k\rangle$, which Algorithm~\ref{algo:sampling} gives without drawing samples. With $N$ samples from each of the $22$ states, and treating the misses of different bitstrings as independent, the pool contains all support bitstrings with probability
\begin{equation}
    P(N)=\prod_{x\neq x_0}\Bigl[1-\prod_{k=1}^{22}\bigl(1-q_k(x)\bigr)^N\Bigr].
\end{equation}
Figure~\ref{fig:skqd}(b) shows the total number of samples $22N$ at which $P(N)=1/2$. In $30$ settings with patches of three to five qubits, covering first-order Trotter circuits at several steps and the device's circuits, the medians over $20$ runs with actual samples agree with these predictions within their statistical errors.

\paragraph{Order of the terms and exact check on single blocks.}
The order in which a Trotter step applies the terms of $H$ changes the states that the circuits prepare, and with them the number of samples that SKQD needs. We test this dependence on uncompressed circuits using the Trotter formula of the experiment, in which pairs of first-order steps, with the second in reverse order, implement an even number of time steps, and one more first-order step is added for an odd number. With the shots of the experiment, $\ell=6$ and $D=5$, the order of the Hamiltonian file gives the exact energy at $d=10$ and the reversed order at $d=11$, whereas two random orders do not give it up to $d=12$, the largest Krylov dimension that we computed for them. The experiment used the order set by Rustiq, so results from our Trotter circuits do not compare directly with those of the device. The direct comparison is that of Fig.~\ref{fig:skqd}(a), which uses the circuits of the device.

On a single block, the states that these circuits prepare can be computed exactly (Table~\ref{tab:skqd_blocks}). We consider each block alone, and each block together with the qubits that its couplings touch. When we remove a coupling that leaves the qubits under consideration, we also subtract its one-qubit parts, which the Hamiltonian file merges into its one-qubit terms, so the ground state remains supported on the eight support bitstrings of the block. The shots are distributed over the circuits in the experiment's proportions, and all numbers follow from the probabilities of the support bitstrings, without sampling. Our samples are close to the exact distributions at the first time step, with total variation distances of $0.01$ to $0.03$, and move away from them over the first ten. From then on, they assign the support bitstrings about half their exact probability, and they need $2.8$ to $6.5$ times as many shots as exact samples to contain all eight by $d=10$. Independent qubits drawn from the same representations ($D=0$) need fewer shots than our samples on every model, whereas independent qubits from single-qubit patches ($\ell=1$) need several times more. In this test, representation accuracy matters more than correlations between the sampled bits. Since SKQD needs to sample every support bitstring only once, not with its exact frequency, this loss of probability increases the number of shots by a moderate factor while keeping the energy exact.

\section{Sampling handwritten digits from Pauli moments}\label{app:mnist}

\begin{figure*}[t]
    \centering
    \includegraphics{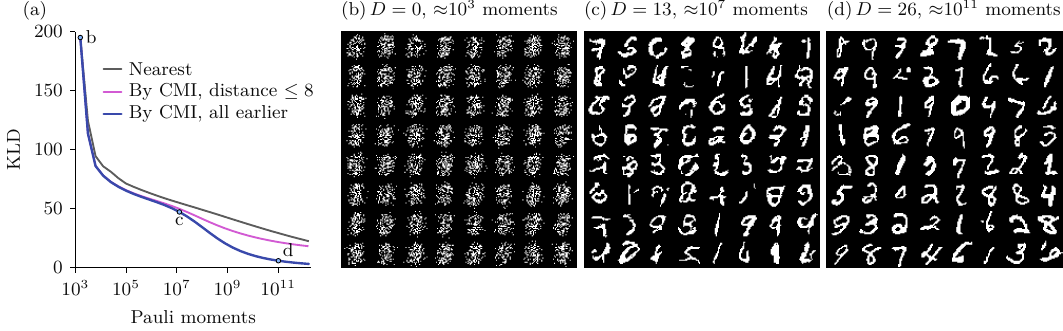}
    \caption{\textbf{Sampling handwritten digits from Pauli moments.} (a) KLD between the empirical distribution $p$ of the binarized MNIST training images and the sampled distribution $\tp$ against the number of Pauli moments that the sampler reads, as the context size grows from $D=0$ to $30$. The context of a pixel holds the nearest earlier pixels (grey), or the earlier pixels chosen by their CMI with it, among those within distance $8$ (pink) or among all of them (blue). Contexts chosen by CMI among all earlier pixels reach a given KLD with far fewer moments. (b)--(d) Samples drawn with the contexts of the blue curve at the three context sizes marked in (a). As the contexts grow, the samples turn from independent pixels into strokes and then into digits.}
    \label{fig:mnist}
\end{figure*}

Algorithm~\ref{algo:sampling} only uses the coefficients of diagonal Pauli strings. It can thus also sample from a classical distribution over bitstrings for which these coefficients are known. Here we illustrate this use on images of handwritten digits, a standard test for generative models, where sample quality can be judged by eye. Since the coefficients follow exactly from the images, there is no state error, and only the CMI error remains, which the contexts control. We find that the samples turn from noise into recognizable digits as the contexts grow, and that contexts chosen by CMI need far fewer coefficients than contexts chosen by distance to reach the same accuracy (Fig.~\ref{fig:mnist}).\\

\paragraph*{Dataset.}
We consider the MNIST dataset of handwritten digits~\cite{lecun1998mnist}, with $60\,000$ training images of $28\times28$ pixels. We map each pixel to a qubit, so that $n=784$, and set $x_j=1$ if pixel $j$ is brighter than half of the maximum intensity. The target $p$ is the empirical distribution of these binarized images, that is, the Born distribution of the diagonal state $\rho=\sum_xp(x)|x\rangle\langle x|$. The coefficients $c_P$ of this state [Eq.~\eqref{eq:rho_pauli_expansion}] are nonzero only for diagonal Pauli strings $P$, where they are simply the average of the value $\pm1$ of $P$ over the training images. We call these coefficients \textit{Pauli moments}.\\

\paragraph*{Sampling.}
At step $j$, Algorithm~\ref{algo:sampling} reads the $2^{|C_j|+1}$ Pauli moments on the pixels $A_j=C_j\cup\{j\}$. They are equivalent to the marginal $p(x_{A_j})$ [Eq.~\eqref{eq:marginal}], which in practice we obtain by counting how often each outcome on $A_j$ appears in the training images. Because these moments are exact, the state error in Theorem~\ref{thm:sampling-reduced-states} vanishes, and the KLD is the CMI error alone, $\KL(p\|\tp)=\sum_jI_j$, which we compute exactly. Moreover, we can compute any moment from the images, so the contexts are not limited by patch size.

This leaves the sampling order and the contexts to choose. We draw pixels from most to least uncertain, that is, sorted by the entropy of their marginals $p(x_j)$, which in our tests gave lower KLD at large contexts than drawing them row by row. Every pixel is conditioned on up to $D$ of the pixels drawn before it, and we compare three ways of choosing them. The first takes the earlier pixels closest to pixel $j$, with distances counted in steps on the pixel grid, as in Section~\ref{subsec:representation}. The other two choose the contexts by CMI. Starting from the empty context, we repeatedly add the earlier pixel $i$ with the largest CMI $I(x_j;x_i\given x_{C_j})$, the pixel that most reduces the CMI error $I_j$ in Eq.~\eqref{eq:sampling-cmi}. The same greedy rule chooses the contexts of the QAOA states in Appendix~\ref{app:qaoa_details}, there among the qubits of a patch. Here, the candidates are either the earlier pixels within distance $8$ of pixel $j$ or all earlier pixels.

Finally, the bits drawn on a context can form an outcome $x_{C_j}$ that appears in no training image, for which the probability in Eq.~\eqref{eq:conditional} is undefined. In this case, we remove pixels from the context, the last added first, until the outcome appears in at least one training image. This does not affect the KLD, since it never happens on a training image. \\

\paragraph*{Results.}
Figure~\ref{fig:mnist}(a) shows the KLD against the number of Pauli moments that the sampler reads, $\sum_j2^{|C_j|+1}$, for $D=0$ to $30$, not counting the moments evaluated to choose the contexts. For all three choices, the KLD decreases as the contexts grow. Up to about ten context pixels, the two CMI choices give nearly the same KLD, slightly below that of the nearest pixels. For larger contexts, however, it matters which pixels are available. With all earlier pixels as candidates, the sampler reaches the KLD of the largest nearest-pixel contexts with more than a thousand times fewer moments, whereas restricting to distance $8$ loses most of this gain. Distant pixels of a digit thus appear to carry information that nearby ones do not.

Figures~\ref{fig:mnist}(b)--(d) show samples drawn with the contexts chosen by CMI among all earlier pixels. Without contexts ($D=0$), every pixel is drawn independently, and the samples are noise concentrated where digits usually are. At $D=13$, the samples consist of connected strokes, some of which form digits, and at $D=26$ most of them are recognizable digits.

We note that $p$ is the distribution of the training images themselves, so the KLD vanishes for a sampler that only returns training images. At $D=26$, the sampler reads $2^{27}$ moments per pixel, far more than there are training images, and about one in seven of its samples is an exact copy of a training image. How well such a sampler generalizes to unseen digits is thus a separate question, which we do not address here.\\

\paragraph*{Related work.}
Recent works examine when such classical sampling from expectation values is possible~\cite{crognaletti2026train, ponce2026raising, kurkin2026towards, dunjko2026benchmarking} and where it may remain hard~\cite{kurkin2026towards, dunjko2026benchmarking}. Their main samplers differ from ours, but Ref.~\cite{crognaletti2026train} also considers a tree-based sampler with some similarities. It draws the bits one at a time, each conditioned on a small set of earlier bits, with probabilities computed from the moments on these sets. It chooses the sets by the mutual information of each earlier bit with the new bit, whereas we choose them by the CMI, the quantity that sets the error in Theorem~\ref{thm:sampling-reduced-states}. Unlike that work, we do not sample from the moments of trained IQP circuits here. Classical spoofing of IQP circuits has also been studied in other settings. Ref.~\cite{ponce2026raising} spoofs the linear cross-entropy benchmark of sparse IQP circuits, and Ref.~\cite{ptavcek2026ideal} proposes an IQP-based test of quantum processors and benchmarks it against classical samplers.

\end{document}